\pdfoutput=1
\documentclass[11pt,letterpaper]{article}
\usepackage[margin=1in]{geometry}
\usepackage[T1]{fontenc}
\usepackage{lmodern}
\usepackage{microtype}
\usepackage{amsmath,amssymb,amsthm,mathtools}
\usepackage{array,booktabs,enumitem,longtable}
\usepackage{tcolorbox}
\usepackage{tikz}
\usetikzlibrary{arrows.meta,calc,positioning,decorations.pathreplacing,patterns}
\usepackage{url}
\usepackage[colorlinks=true,linkcolor=blue,citecolor=blue,urlcolor=blue]{hyperref}
\usepackage[capitalize,noabbrev,nameinlink]{cleveref}
\hypersetup{pdftitle={A superlinear quantum query lower bound for four-cycle detection},
pdfauthor={Troy Lee}}

\newtheorem{theorem}{Theorem}
\newtheorem{lemma}[theorem]{Lemma}
\newtheorem{proposition}[theorem]{Proposition}

\theoremstyle{definition}
\newtheorem{definition}[theorem]{Definition}
\theoremstyle{remark}
\newtheorem{remark}[theorem]{Remark}
\theoremstyle{plain}
\crefname{claim}{Claim}{Claims}
\tcbset{mainbox/.style={colback=black!8,colframe=black!8,boxrule=0pt,sharp corners,
  boxsep=0pt,left=8pt,right=8pt,top=6pt,bottom=6pt,before skip=10pt,after skip=10pt}}
\newtheorem{mainthm}[theorem]{Theorem}
\tcolorboxenvironment{mainthm}{mainbox}

\crefname{mainresult}{Result}{Results}
\tcolorboxenvironment{mainresult}{mainbox}
\AddToHook{env/lemma/begin}{\crefalias{theorem}{lemma}}
\AddToHook{env/proposition/begin}{\crefalias{theorem}{proposition}}
\AddToHook{env/corollary/begin}{\crefalias{theorem}{corollary}}
\AddToHook{env/claim/begin}{\crefalias{theorem}{claim}}
\AddToHook{env/definition/begin}{\crefalias{theorem}{definition}}
\AddToHook{env/remark/begin}{\crefalias{theorem}{remark}}

\definecolor{figureblue}{RGB}{35,76,108}
\definecolor{figureorange}{RGB}{156,78,20}
\tikzset{
  vertex/.style={circle,draw=black,fill=white,minimum size=5mm,inner sep=0pt,font=\small},
  marked/.style={vertex,fill=figureblue,text=white},
  edge/.style={draw=figureblue,line width=0.9pt},
  special edge/.style={draw=figureorange,line width=1.1pt,dashed},
  region/.style={draw=black!55,fill=black!7,rounded corners=3pt},
  figure text/.style={font=\small,align=center},
}

\newcommand{\eps}{\varepsilon}
\newcommand{\tO}{\widetilde O}
\newcommand{\lean}[1]{\nolinkurl{#1}}

\newcommand{\gridcell}[3]{\ifnum#3=1 \fill[black!70] (#1,#2) rectangle ++(1,1);\fi
  \draw (#1,#2) rectangle ++(1,1);}
\newcommand{\E}{\mathbb{E}}

\newcommand{\norm}[1]{\lVert #1\rVert}
\newcommand{\ip}[2]{\langle #1,#2\rangle}
\newcommand{\cA}{\mathcal{A}}
\newcommand{\cB}{\mathcal{B}}
\newcommand{\cC}{\mathcal{C}}
\newcommand{\cG}{\mathcal{G}}
\DeclareMathOperator{\supp}{supp}
\DeclareMathOperator{\maxdeg}{maxdeg}

\title{A superlinear quantum query lower bound for four-cycle detection}
\author{Troy Lee\thanks{Centre for Quantum Software and Information, University of
Technology Sydney.  \url{troyjlee@gmail.com}}}
\date{}

\begin{document}
\pagenumbering{roman}
\maketitle
\thispagestyle{empty}

\begin{abstract}
\normalsize
We investigate how many quantum queries are needed to determine if a graph has a four-cycle in
the adjacency-matrix model. In this model, one query reveals whether two vertices of the
unknown $N$-vertex graph are adjacent. Childs and Kothari gave an algorithm with
$\tO(N^{5/4})$ queries. The best lower bound was the $\Omega(N)$ bound from unstructured search.
We prove:
\begin{itemize}[nosep]
\item Every bounded-error algorithm needs $\Omega(N^{19/18})$ queries, even when the graph is
  bipartite with a known bipartition and contains at most one four-cycle.
\item $O(N^{5/4})$ queries suffice, without logarithmic factors. More generally, $O(N\sqrt D)$
  queries suffice when $D\ge1$ and every input without a four-cycle has root-mean-square degree
  at most $D$.
\end{itemize}
For the lower bound we follow the method that Cornelissen, Gilani, and Zhou developed for
triangle finding. We compare a random bipartite graph conditioned to have no four-cycle with one
containing a single planted four-cycle, through a map on inputs that almost commutes with every
query. The upper bound is a single dual adversary solution whose weights grow with the number of
neighbors found so far. Both theorems are formalized in Lean~4.
\end{abstract}

\clearpage
\pagenumbering{arabic}

\section{Introduction}\label{sec:introduction}

Let $G$ be a simple undirected graph on the vertex set $[N]=\{1,\dots,N\}$. A \emph{four-cycle}
of $G$ is a sequence of four distinct vertices $a,b,c,d$ such that $ab$, $bc$, $cd$ and $da$ are
edges; the chords $ac$ and $bd$ may or may not be edges. \emph{Four-cycle detection} asks whether $G$ contains a four-cycle, and an
algorithm solves it with bounded error if it answers correctly with probability at least $2/3$
on every graph. Equivalently, the algorithm must decide whether two distinct vertices have two
distinct common neighbors. In this paper we study the quantum query complexity of determining if
a graph has a four-cycle in the adjacency-matrix model.

Subgraph detection has long served as a test bed for quantum query algorithms. Triangle finding
drove the development of quantum walk algorithms: Magniez, Santha, and Szegedy~\cite{MSS07} gave $\tO(N^{13/10})$ queries, and after a
long line of work Le Gall~\cite{LeGall14} reached $\tO(N^{5/4})$, which Carette, Laurière, and
Magniez~\cite{CLM17} improved to $O(N^{5/4})$ with extended learning graphs. The same paper of
Magniez, Santha, and Szegedy detects every fixed $k$-vertex subgraph with $\tO(N^{2-2/k})$
queries, which is $\tO(N^{3/2})$ for the four-cycle.

The four-cycle is the smallest bipartite cycle, and graphs without it are sparse: a graph with
no four-cycle has $O(N^{3/2})$ edges~\cite{KST54,Rei58}. The reason is a counting argument we
use later. A path of length two has two distinct endpoints and a middle vertex adjacent to both.
Two different paths of length two with the same endpoints have different middle vertices, which
are two common neighbors of those endpoints. So if no two vertices have two common neighbors,
different paths of length two have different pairs of endpoints, and there are at most
$\binom N2$ such paths. On the other hand, a vertex $v$ of degree $d_v$ is the middle vertex of
exactly $\binom{d_v}2$ paths of length two, one for each pair of its neighbors. Hence
$\sum_v\binom{d_v}{2}\le\binom N2$. As $\sum_vd_v=2m$, where $m$ is the number of edges, the
Cauchy--Schwarz inequality $\sum_vd_v^2\ge4m^2/N$ turns this into $m=O(N^{3/2})$. This bound is
attained up to a constant factor~\cite{Rei58}: the incidence graph of a finite projective plane of order $q$ has $2(q^2+q+1)$ vertices, all of degree $q+1$, and no
four-cycle, since two points lie on a single common line. Childs and Kothari exploited this
sparsity~\cite[Theorem~4.12]{CK12}: they detect a four-cycle with $\tO(N^{5/4})$ queries, below
the bound then known for triangles~\cite{MSS07}.

Lower bounds have been harder to come by. The adversary method with nonnegative weights is limited
by the certificate complexity of the problem~\cite{SS06,Zha05}, and a single copy of $H$ certifies
a positive input with a constant number of edges, so that method gives no superlinear lower bound
for subgraph detection. In 2026,
Gilani and Zhou~\cite{GZ26} gave the first superlinear lower bounds for subgraph detection:
$N^{19/18-o(1)}$ queries for the four-clique $K_4$, superlinear bounds for every connected graph
of chromatic number at least four, and superlinear bounds for the complete bipartite graph
$K_{r,r}$ when $r\ge10$. They write that smaller complete bipartite graphs, including the
four-cycle $K_{2,2}$, remain open~\cite[Section~1.4]{GZ26}. Shortly after, Cornelissen, Gilani,
and Zhou~\cite{CGZ26} proved that triangle finding needs $\Omega(N^{13/12})$ queries, which gives
the same lower bound for every fixed connected non-bipartite graph~\cite[Corollary~1.2]{CGZ26}.
Neither result applies to the four-cycle, which is bipartite. This leaves the question:
\begin{center}
\emph{Does four-cycle detection need superlinearly many queries?}
\end{center}
We answer this question. The first result is a lower bound.

\begin{mainthm}[Lower bound]\label{thm:lower}
Let $N\ge10^{45}$. Every quantum algorithm that decides whether an $N$-vertex graph, given by its
adjacency-matrix oracle, contains a four-cycle, with success probability at least $2/3$ on every
graph, makes at least $N^{19/18}/10^{48}$ queries. The same bound holds for an algorithm that is
required to be correct only on bipartite graphs with parts $\{1,\dots,\lfloor N/2\rfloor\}$ and
$\{\lfloor N/2\rfloor+1,\dots,N\}$ that contain at most one four-cycle.
\end{mainthm}

In particular, four-cycle detection has bounded-error quantum query complexity
$\Omega(N^{19/18})$. The same bound was shown independently by Senge~\cite{Sen26}, as the case
$v=4$ of an $\Omega(N^{1+1/(6(v-1))})$ lower bound for detecting or finding any fixed 2-connected
graph on $v$ vertices. That proof also follows the triangle lower bound of Cornelissen, Gilani,
and Zhou, run on a blow-up of the graph. Gilani and Zhou's lower bound for $K_4$ has the same
exponent, up to the $o(1)$, by a different method.

The second result removes the logarithmic factors from the algorithm of Childs and Kothari. Its
general form depends only on the degrees of the inputs without a four-cycle.

\begin{mainthm}[Upper bound]\label{thm:upper}
Let $N\ge2$. Four-cycle detection on $N$-vertex graphs has bounded-error quantum query complexity
at most $1.7\cdot10^5\,N^{5/4}$. More generally, let $D\ge1$ and let $\cG$ be a set of graphs on
$[N]$ such that every graph in $\cG$ without a four-cycle satisfies $\sum_v d_v^2\le ND^2$. Then
four-cycle detection on inputs from $\cG$ has bounded-error quantum query complexity at most
$1.4\cdot10^5\,N\sqrt D$. The graphs in $\cG$ that contain a four-cycle may have arbitrary
degrees.
\end{mainthm}

In particular, four-cycle detection has bounded-error quantum query complexity $O(N^{5/4})$,
without logarithmic factors. The first bound follows from the second, since a graph without a
four-cycle satisfies $\sum_v d_v^2\le2N(N-1)$, so we may take $D=\sqrt{2N}$, and
$1.4\cdot2^{1/4}<1.7$. As another example, if every input without a four-cycle has
root-mean-square degree $O(N^{1/3})$, then $O(N^{7/6})$ queries suffice, even if some vertices have much larger degree. For triangle finding, Carette, Laurière,
and Magniez gave a bound that depends on a second moment of the degrees~\cite[Theorem~5.3]{CLM17}.
The two theorems leave a gap between the exponents $19/18\approx1.056$ and $5/4$.

\paragraph{Approach.}
For the lower bound we use the method of Cornelissen, Gilani, and Zhou~\cite{CGZ26}. It compares
the computation of the algorithm on two input distributions: random graphs conditioned to have
no copy of the pattern, and random graphs with one planted copy. The comparison goes through a
linear map on input registers that sends the first computation close to the second, in the
transfer framework of Belovs~\cite{Bel26}. To keep the
map nearly commuting with each query, the method first averages the computation over local
resamplings of the input. We work with $n\times n$ bipartite graphs, where a four-cycle is a
$2\times2$ all-ones submatrix, and plant one such submatrix in a random bipartite graph
conditioned to have none. Our local map and our averaging over the vertices of the planted
four-cycle are the analogues of those Cornelissen, Gilani, and Zhou use for a planted triangle.
As for triangles~\cite[Section~2.4]{CGZ26}, a query to an edge slot $e$ matters only for the planted
copies that contain $e$ or share one vertex with it. What is new is the bookkeeping for
four-cycles: the density is capped by the number of paths of length two, the planted copies
containing $e$ (about $n^2$ of them) and those sharing one vertex with $e$ (about $n^3$) have
different costs, and balancing the two gives the exponent $19/18$. A search-to-decision
reduction with vertex masks then turns a decision algorithm into one that finds the planted
four-cycle, and it keeps the promise that the input has at most one
four-cycle.

For the upper bound we construct an extended learning graph, the model with which Carette,
Laurière, and Magniez~\cite{CLM17} removed the logarithmic factors from triangle finding. Its
complexity bounds the query complexity through a solution of the dual adversary bound, the dual
form of the general adversary bound of H{\o}yer, Lee, and \v{S}palek~\cite{HLS07}, which
characterizes bounded-error query complexity up to a constant factor~\cite{HLS07,Rei11,LMRSS11}.
Our learning graph follows a classical query strategy. Lin and Lin~\cite{LL16} turned such a
strategy into a quantum algorithm whose cost depends on the number of unexpected answers, and Beigi
and Taghavi~\cite{BT20} (see also~\cite{CMP25}) proved this through a dual solution. Our weights
depend on the answers, as in the sparse loading of Carette, Laurière, and
Magniez~\cite[Lemma~3.8]{CLM17}, which already lets a weight depend on the number of ones read so
far. Our strategy is simple: read the whole
neighborhood of a vertex $v$, then for each other vertex $u$ look for two neighbors of $v$
adjacent to $u$. Its weights depend on the number of neighbors of $v$ found so far. Because the
whole algorithm is one learning graph, there are no degree classes to iterate over and no
subroutines to amplify, which is where the logarithmic factors of the earlier algorithm come
from.

\paragraph{Lean formalization.}
Both theorems are formalized in Lean~4 with Mathlib, on top of the library \emph{Quantum Query
Complexity in Lean}~\cite{LeeQQC26}, which provides query algorithms, the dual adversary bound with
an explicit extracted algorithm, and the comparison theorem and resampling estimates
of~\cite{CGZ26}. The formalization uses only the standard axioms, and it states both theorems as printed, with
their explicit constants, for the oracle $O_x$ of \cref{sec:preliminaries}, indexed by
the pairs of distinct vertices; it proves that the library's own oracle has the same query
counts (\cref{app:lean}). \Cref{app:lean} maps each numbered result to its Lean counterpart and
lists the differences: the vector form of the dual adversary bound is not formalized for promise
problems, since the formal proof derives the learning-graph theorem directly; the query count of
the masked finder is formalized in a weaker form that suffices for the theorems; and a remark on
our learning graph is not formalized.

\paragraph{Organization.}
\Cref{sec:overview} explains the ideas of both proofs. \Cref{sec:preliminaries} fixes notation and
collects the results we use from the literature. \Cref{sec:distributions,sec:stars,sec:query,sec:finding}
prove \cref{thm:lower}, and \cref{sec:upper} proves \cref{thm:upper}.

\section{Overview of the proofs}\label{sec:overview}

\subsection{The lower bound}\label{sec:overview-lower}

\paragraph{Hard inputs.}
It suffices to consider bipartite graphs with known parts $L$ and $U$ of size $n=\lfloor
N/2\rfloor$ (one more isolated vertex when $N$ is odd). Such a graph is an $n\times n$ Boolean
matrix $x$, with rows indexed by $L$ and columns by $U$. We call its $m=n^2$ entries
\emph{edge slots}, whether they are $0$ or $1$, and say that a slot is \emph{filled} in $x$ if its
entry is $1$, that is, if it holds an edge of the graph. A \emph{rectangle} is a pair of rows and a
pair of columns; it is \emph{present} in $x$ if its four slots are filled, and the four-cycles of
the graph are its present rectangles. There are $M=\binom n2^2$ rectangles. Our \emph{negative distribution} $\mu$ sets each
entry to $1$ independently with probability $p$ and conditions on the event that no rectangle is
present. Our \emph{positive distribution} $\mu^+$ picks a rectangle $C$ uniformly at random, samples the
entries outside $C$ conditioned on $C$ becoming the only rectangle once its entries are filled in,
and then sets the four entries of $C$ to $1$. The algorithm does not see $C$. At the end of this
subsection we turn a decision algorithm into one that finds the planted rectangle, so it suffices
to show that finding it needs $\Omega(n^{19/18})$ queries.

\paragraph{Comparison of computations.}
Cornelissen, Gilani, and Zhou~\cite[Theorem~4.1]{CGZ26}, building on the transfer framework of
Belovs~\cite{Bel26}, compare the computations on the two distributions as follows. Let
$\psi_x^t$ be the state of the algorithm after $t$ queries on input $x$. It is convenient to treat
a family of such states as one object. A \emph{function} on a set of inputs is any map $f$ from
those inputs to workspace vectors. The states on negative inputs form a function
$\psi^t\colon x\mapsto\psi_x^t$ on negative inputs, and the states on positive inputs form a
function $\psi^{+,t}\colon y\mapsto\psi_y^t$ on positive inputs. We measure a function on negative
inputs by $\norm f^2=\E_{x\sim\mu}\norm{f(x)}^2$ and $\norm f_\infty=\max_x\norm{f(x)}$, and a
function on positive inputs in the same way, with $\mu^+$ in place of $\mu$; so
$\norm{\psi^t}=\norm{\psi^{+,t}}=1$. The unitaries of the algorithm act on every $\psi_x^t$ in the
same way. In the phase form of the oracle, a query to the slot $e$ multiplies $\psi_x^t$ by
$(-1)^{x_e}$. Write $Q_e$ for this operator on functions on negative inputs,
$(Q_ef)(x)=(-1)^{x_e}f(x)$, and $Q^+_e$ for the same formula on functions on positive inputs; they
act on different spaces, because no input is both negative and positive. Suppose a linear map $\Upsilon$ sends functions on negative inputs
to functions on positive inputs, with each value $(\Upsilon f)(y)$ a combination of values $f(x)$
whose coefficients sum to $1$, and that it almost commutes with every query:
\begin{equation}\label{eq:overview-criterion}
  \norm{(Q_e^+\Upsilon-\Upsilon Q_e)f}^2\le\alpha\norm f^2+\beta\norm f_\infty^2
  \qquad\text{for every slot $e$ and every function $f$.}
\end{equation}
We call $(Q_e^+\Upsilon-\Upsilon Q_e)f$ the \emph{discrepancy} of the query to $e$: the difference
between querying after applying $\Upsilon$ and querying before. Then an algorithm making $t$ queries finds the planted rectangle with probability $\sigma$ at most
$(t+4)^2(\alpha+m\beta)$. The idea is that $\Upsilon\psi^t$ is a computation on positive inputs
assembled from the negative states, which carry no information about any rectangle. Before the
first query, $\Upsilon\psi^0=\psi^{+,0}$, because all initial states are equal and the
coefficients sum to $1$. The two keep agreeing through the unitaries, which commute with
$\Upsilon$, and each query moves $\Upsilon\psi^t$ and $\psi^{+,t}$ apart by at most
$\sqrt{\alpha+m\beta}$. The criterion is needed for every function, not only for $\psi^t$, because
a query in superposition applies $Q_e$ to the part of $\psi^t$ whose index register holds $e$. The
$4$ pays for checking the four slots of the output. We will obtain
$\alpha=O(n^{-19/9})$ and a negligible $\beta$, which gives $t=\Omega(n^{19/18})$.

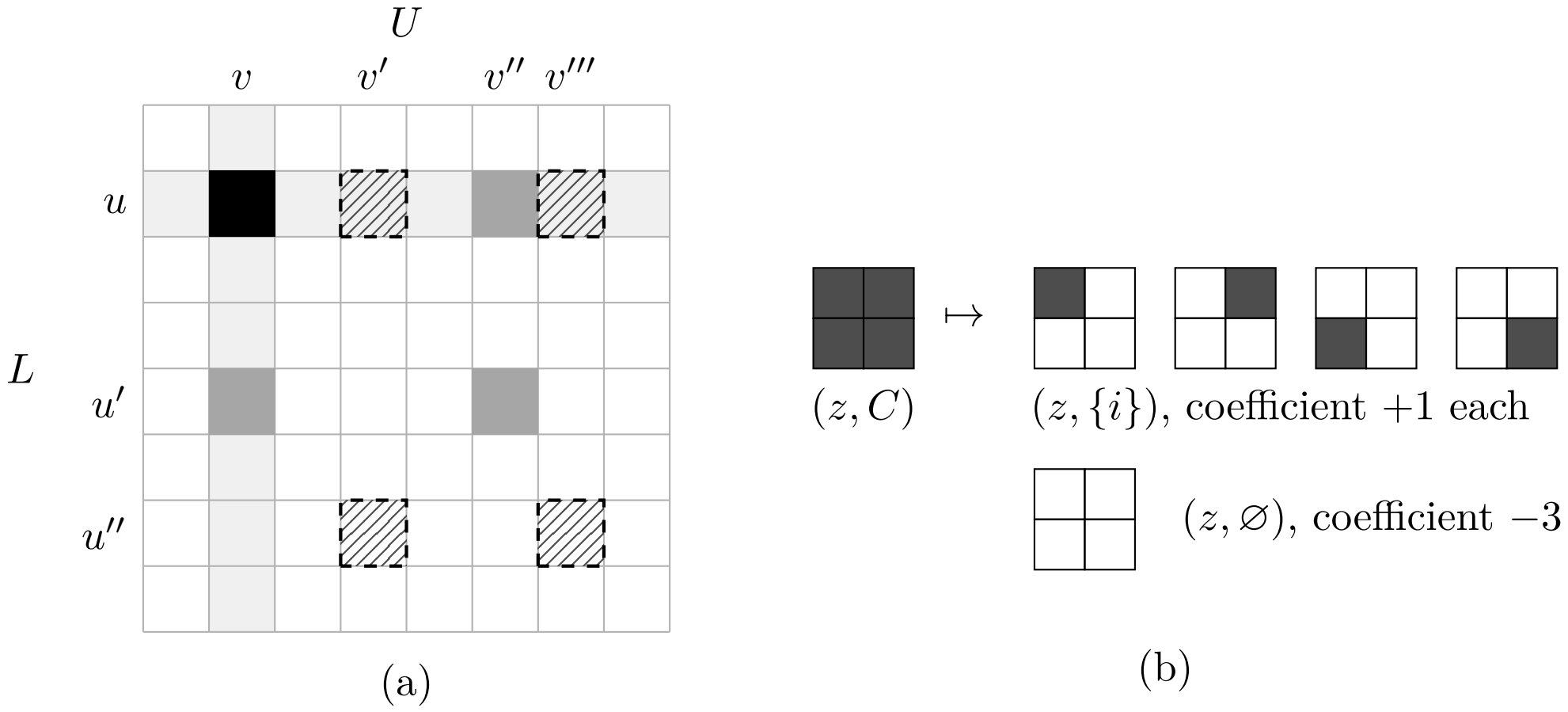
\begin{figure}[t]
\centering
\begin{tikzpicture}[x=0.55cm,y=0.55cm]
  \fill[black!6] (0,6) rectangle (8,7);
  \fill[black!6] (1,0) rectangle (2,8);
  \foreach \i in {0,...,8} {\draw[black!30] (0,\i) -- (8,\i); \draw[black!30] (\i,0) -- (\i,8);}
  \foreach \c/\r in {5/7,1/4,5/4} {\fill[black!35] (\c,\r-1) rectangle (\c+1,\r);}
  \foreach \c/\r in {3/7,6/7,3/2,6/2} {\fill[pattern=north east lines,pattern color=black!70] (\c,\r-1) rectangle (\c+1,\r);
     \draw[black,dashed,line width=0.8pt] (\c,\r-1) rectangle (\c+1,\r);}
  \fill[black] (1,6) rectangle (2,7);
  \node[font=\small,anchor=east] at (0,6.5) {$u$};
  \node[font=\small,anchor=east] at (0,3.5) {$u'$};
  \node[font=\small,anchor=east] at (0,1.5) {$u''$};
  \node[font=\small,anchor=south] at (1.5,8) {$v$};
  \node[font=\small,anchor=south] at (5.5,8) {$v''$};
  \node[font=\small,anchor=south] at (3.5,8) {$v'$};
  \node[font=\small,anchor=south] at (6.5,8) {$v'''$};
  \node[font=\small,anchor=east] at (-1.4,4) {$L$};
  \node[font=\small,anchor=south] at (4,8.8) {$U$};
  \node[font=\small] at (4,-0.8) {(a)};
  \begin{scope}[shift={(5.6cm,2.2cm)},x=0.42cm,y=0.42cm]
    \gridcell{0}{1}{1}\gridcell{1}{1}{1}\gridcell{0}{0}{1}\gridcell{1}{0}{1}
    \node[font=\small] at (1,-0.8) {$(z,C)$};
    \node[font=\small] at (3,1) {$\mapsto$};
    \foreach \k/\a/\b/\c/\d in {0/1/0/0/0,1/0/1/0/0,2/0/0/1/0,3/0/0/0/1} {
      \pgfmathsetmacro{\xx}{4.4+2.8*\k}
      \gridcell{\xx}{1}{\a}\gridcell{\xx+1}{1}{\b}\gridcell{\xx}{0}{\c}\gridcell{\xx+1}{0}{\d}
    }
    \node[font=\small,anchor=west] at (4,-0.8) {$(z,\{i\})$, coefficient $+1$ each};
    \gridcell{4.4}{-3}{0}\gridcell{5.4}{-3}{0}\gridcell{4.4}{-4}{0}\gridcell{5.4}{-4}{0}
    \node[font=\small,anchor=west] at (7,-3) {$(z,\varnothing)$, coefficient $-3$};
    \node[font=\small] at (7,-6) {(b)};
  \end{scope}
\end{tikzpicture}
\caption{(a) The edge slots of an $n\times n$ bipartite input, with rows $L$ and columns $U$. The
query is to the black slot $e=(u,v)$; the stars of $u$ (its row) and of $v$ (its column) are
lightly shaded. The black slot and the three dark gray slots form a rectangle through $e$; there
are $(n-1)^2$ such rectangles. The hatched slots form a rectangle that contains the vertex $u$ but not
$v$: it does not contain $e$, but its star at $u$ does. There are about $n^3/2$ such rectangles,
and as many containing $v$ but not $u$. A query to $e$ affects $\Upsilon f$ only through these two
kinds of rectangles. (b) The local map $T_C$ sends the positive input $(z,C)$ to a combination of
five negative inputs, shown by the four entries of $C$: the four inputs keeping one slot of $C$ filled,
and the input keeping none. All six inputs agree with $z$ outside $C$.}
\label{fig:families}
\end{figure}

\paragraph{The local map.}
Fix a rectangle $C$, and write an input as $(z,J)$, where $z$ lists the entries outside $C$ and
$J\subseteq C$ is the set of slots of $C$ that are filled. A positive input with planted rectangle
$C$ is then $(z,C)$. Emptying the four slots of $C$ gives the negative input
$(z,\varnothing)$, and keeping a single slot $i$ of $C$ filled gives a negative input $(z,\{i\})$.
As Cornelissen, Gilani, and Zhou do for
triangles~\cite[(2.3)]{CGZ26}, we define a linear map $T_C$ that takes a function $f$ on negative
inputs to a function $T_Cf$ on the positive inputs whose planted rectangle is $C$. Its value at
each such input $(z,C)$ combines the values of $f$ at these five negative inputs
(\cref{fig:families}(b)):
\begin{equation}\label{eq:overview-local}
  (T_Cf)(z,C)=\sum_{i\in C}f(z,\{i\})-3f(z,\varnothing).
\end{equation}
This is affine extrapolation: with $a=f(z,\varnothing)$ and $b_i=f(z,\{i\})-a$, the formula
$a+\sum_{i\in S}b_i$ agrees with $f$ at the five negative inputs $(z,S)$ with $|S|\le1$, and
$(T_Cf)(z,C)$ is its value $a+\sum_{i\in C}b_i$ at $S=C$. So if the states of the algorithm
depended affinely on the four entries of $C$, $T_C$ would carry the negative states exactly to the
positive one. In particular $T_C1=1$, where $1$ denotes the constant function with value $1$ (a
function with the one-dimensional workspace $\mathbb C$), because $4-3=1$.

\paragraph{The local discrepancy.}
The criterion~\eqref{eq:overview-criterion} asks how far $T_C$ is from commuting with a query to a
slot $e$. The query multiplies the value at an input by $-1$ if $e$ is filled there and by $1$ if
it is empty; call this the sign of $e$ in that input. Querying after $T_C$ multiplies the value at
$(z,C)$ by the sign of $e$ in $(z,C)$. Querying before $T_C$ multiplies each of the five values $f(z,\{i\})$ and
$f(z,\varnothing)$ by the sign of $e$ in that input. So the two orders agree when all six inputs
give $e$ the same sign. If $e\notin C$, this holds, because all six inputs agree with $z$ outside
$C$; then $Q^+_eT_C=T_CQ_e$. If $e\in C$, it fails: $e$ is filled in $(z,C)$ and in $(z,\{e\})$,
but empty in the other four inputs. Write $f_i=f(z,\{i\})$ and $f_0=f(z,\varnothing)$. Querying
after $T_C$ gives
\[
  (Q^+_eT_Cf)(z,C)=-(T_Cf)(z,C),
\]
since $e$ is filled in $(z,C)$, and querying before $T_C$ gives
\[
  (T_CQ_ef)(z,C)=-f_e+\sum_{i\in C\setminus\{e\}}f_i-3f_0 .
\]
Subtract the second from the first, using~\eqref{eq:overview-local}. The terms with $f_e$ cancel,
because $e$ has the same sign in $(z,C)$ and in $(z,\{e\})$. The other terms have opposite signs, so
they add up, and the \emph{local discrepancy} is
\[
  \bigl((Q^+_eT_C-T_CQ_e)f\bigr)(z,C)=-2\sum_{i\in C\setminus\{e\}}(f_i-f_0).
\]
It is small when the state of the algorithm barely changes between the input $(z,\varnothing)$ and
the inputs $(z,\{i\})$ that fill one other slot $i$ of $C$. Each difference $f_i-f_0$ is between
two negative inputs that differ in one entry. To measure such differences, let $E_i$ average $f$
over resampling the coordinate $i$ from its conditional distribution given the others: if $x^0$
and $x^1$ are $x$ with $x_i$ set to $0$ and to $1$, then
\[
  (E_if)(x)=\frac{\mu(x^0)f(x^0)+\mu(x^1)f(x^1)}{\mu(x^0)+\mu(x^1)},
\]
where a term with $\mu(x^b)=0$ is omitted. Let $D_i=I-E_i$. Then $\norm{D_if}^2$ is the conditional variance of $f$ in the coordinate $i$, which
measures how much $f(x)$ depends on $x_i$, and the mean square of each difference is at most
$\norm{D_if}^2/p$ up to a constant. The factor $1/p$ appears because the entry $i$ is $1$ only with probability about $p$.

\paragraph{Averaging first.}
The conditional variance $\norm{D_if}^2$ need not be small: the algorithm may have just queried
$i$. Following~\cite{CGZ26}, we first average $f$ over local resamplings of the input. Given
weights $w_j\ge0$ on the coordinates and $R>0$, the \emph{averaging operator}
$F=(I+H/R)^{-1}$, with $H=\sum_jw_jD_j$, replaces $f(x)$ by the expected value of $f$ at the end of
a random walk from $x$ that at each step stops with probability $R/(R+\sum_jw_j)$, and otherwise
resamples one coordinate, chosen with probability proportional to its weight, from its conditional
distribution~\cite[(4.6)]{CGZ26}. A smaller $R$ means more averaging. Averaging has two effects.
Afterwards the weighted conditional variances are small, $\sum_jw_j\norm{D_jFf}^2\le(R/4)\norm f^2$.
And it almost commutes with queries: $[Q_e,F]=(w_e/R)FK_eF$, where $K_e=[D_e,Q_e]$ has norm at most
$2\sqrt p$. We average over the four vertex stars of the planted rectangle, as~\cite[(5.14)]{CGZ26}
averages over the three stars of a planted triangle: for a vertex $w$, its \emph{star}
$\mathrm{st}(w)$ is the set of the $n$ slots at $w$, and $F_C=(I+H_C/R)^{-1}$ is the averaging operator with
$H_C=\sum_jh_C(j)D_j$, where the weight $h_C(j)\in\{0,1,2\}$ of the slot $j$ is the number of
its endpoints among the four vertices of $C$. Our comparison map
is $(\Upsilon f)(z,C)=(T_CF_Cf)(z,C)$. Averaging over stars is a trade-off. The average over one
star serves all the rectangles through that vertex, which makes the rectangles through the queried
slot cheap. But a query to $e$ no longer commutes with $F_C$ as soon as a star of $C$ contains $e$,
which brings in the rectangles that meet $e$ in a single vertex.

\paragraph{Choosing the density.}
We take the density $p$ as large as the averaging estimates of~\cite{CGZ26} allow. These
estimates need each coordinate to interact with few others. Two slots $i$ and $j$ \emph{interact} at $x$ if some rectangle contains both and has its other two slots
filled in $x$. For slots $(u,v)$ and $(u,v')$ in the same row, this means a path of length two in
the graph from $v$ to $v'$ through another row, which avoids the star of $u$. So when every vertex
has degree at most $\Delta\approx4np$, a slot interacts with at most $3\Delta^2$ others ($\Delta^2$ in
its row, $\Delta^2$ in its column and $\Delta^2$ disjoint from it), and with at most $\Delta^2$ others
in its own star, however the star itself is set. The star estimate of~\cite{CGZ26} needs
$p\Delta^2\le1/10$, so $n^2p^3$ must be at most a small constant, which caps the density at
$p=O(n^{-2/3})$. The cap binds: the analysis below has the main term $nR/p$, which at the best
choice of $R$ is $n^{5/3}p^{-1/3}$ and decreases as $p$ grows. So we take $p=n^{-2/3}/100$. At
this density, conditioning on having no rectangle is a large change globally, since a random
input has about $n^4p^4/4$ rectangles, but it is mild near a planted rectangle: planting $C$
creates a second rectangle with probability only $O(n^2p^3+np^2)$ (\cref{lem:planting}). Hence
the planted mass of $(z,C)$ is at most a constant times the negative mass of $(z,\varnothing)$
(\cref{lem:masses}), which the mean-square estimate for $T_C$ above uses.

\paragraph{Where the exponent comes from.}
Fix the queried slot $e=(u,v)$. A rectangle containing neither $u$ nor $v$ contributes nothing to
the discrepancy~\eqref{eq:overview-criterion}: $T_C$ commutes with $Q_e$, and $F_C$ puts no weight on
$e$. Two families remain (\cref{fig:families}(a)), as for triangles~\cite[Section~2.4]{CGZ26}. The positive distribution plants one of the $M\approx n^4/4$
rectangles uniformly at random, so their total is divided by $M$. For one rectangle, the discrepancy splits as
\[
  (Q^+_eT_C-T_CQ_e)F_Cf+T_C[Q_e,F_C]f,
\]
the local discrepancy of $T_C$ applied to the averaged function, and the failure of the query to
commute with the averaging. \Cref{tab:families} lists the resulting terms.
\begin{itemize}
\item \emph{The $(n-1)^2$ rectangles through $e$.} The local discrepancy costs
  $p^{-1}\sum_{i\in C\setminus\{e\}}\norm{D_iF_Cf}^2$. Moving $D_i$ past $F_C$
  costs, up to a term for rare inputs, a constant times $\norm{F_CD_if}^2$ plus $(p/R)\norm f^2$ per
  pair $(C,i)$~\cite[Lemma~4.6]{CGZ26}; over the
  $3(n-1)^2$ pairs and with the factor $1/p$, the second part gives the term $n^2/R$. For the first
  part, charge each pair $(C,i)$ to the star at an endpoint of $i$, as
  in~\cite[(2.11)--(2.13) and (2.17)]{CGZ26}. A slot sharing an endpoint with
  $e$ lies in $n-1$ rectangles through $e$, and a slot disjoint from $e$ lies in only one, because
  two opposite slots determine a rectangle. Replacing $F_C$ by the average $F_w$ over the star of $w$
  alone can only increase each term, so the sum is at most $O(n)$ star sums
  $\sum_{j\in\mathrm{st}(w)}\ip{D_jf}{F_wD_jf}$. The star estimate~\cite[Lemma~4.5]{CGZ26} bounds each
  of them by $O(R)\norm f^2$, and this is where the low interaction inside a star is needed. The
  total is $O(nR/p)\norm f^2$. Bounding each rectangle separately would give $n^2R/p$: sharing the
  star averages saves a factor $n$. Finally, the commutator costs $O(1/R^2)\norm f^2$ per rectangle,
  since $\norm{T_C}^2=O(1/p)$ and $\norm{[Q_e,F_C]}^2=O(p/R^2)$, which gives the term $n^2/R^2$.
\item \emph{The about $n^3$ rectangles meeting $e$ in one vertex.} Now $e\notin C$, so the local
  discrepancy vanishes, but $e$ lies in a star of $C$, so $[Q_e,F_C]=R^{-1}F_CK_eF_C$, with squared
  norm $O(p/R^2)$. Bounding $T_C$ by its operator norm $O(p^{-1/2})$ would lose a factor $1/p$.
  Instead we bound it by conditional variances, which costs $O(p/R^2)\norm f^2$ per rectangle, in
  total $O(n^3p/R^2)\norm f^2$, plus conditional variances that the star sums control as above,
  which give the term $n^2/R$.
\end{itemize}
The two main terms balance when $nR/p=n^3p/R^2$, that is at $R=(np)^{2/3}=\Theta(n^{2/9})$, where
both are $\Theta(n^{17/9})$; the other terms are smaller. Dividing by $M$ gives
$\alpha=O(n^{-19/9})$. The term $\beta$ collects inputs with a vertex of degree above $\Delta$,
which have probability $n^{-\omega(1)}$, so $m\beta$ is negligible. Hence
$\sqrt\sigma\le(t+4)\,O(n^{-19/18})$, and finding the planted rectangle with constant probability
needs $\Omega(n^{19/18})$ queries. The exponent is thus set by two constraints together: the
density cap $p=\Theta(n^{-2/3})$ and the balance between the two families.

\begin{table}[t]
\centering\small
\begin{tabular}{@{}lllll@{}}
\toprule
Rectangles $C$ & Number & Source & Term of $M\alpha$ & Order\\
\midrule
through $e$ & $(n-1)^2$ & local discrepancy, star sums & $nR/p$ & $n^{17/9}$ (main)\\
 & & local discrepancy, moving $D_i$ past $F_C$ & $n^2/R$ & $n^{16/9}$\\
 & & $T_C[Q_e,F_C]$ & $n^2/R^2$ & $n^{14/9}$\\
one endpoint of $e$ & $\approx n^3$ & $T_C[Q_e,F_C]$ & $n^3p/R^2$ & $n^{17/9}$ (main)\\
 & & conditional variances of $[Q_e,F_C]f$ & $n^2/R$ & $n^{16/9}$\\
the rest & $\approx n^4/4$ & none & $0$ & \\
\bottomrule
\end{tabular}
\caption{The terms of $M\alpha$, up to constant factors, for a query to the slot $e$, with the
orders they have for $p=n^{-2/3}/100$ and $R=(np)^{2/3}$.}
\label{tab:families}
\end{table}

\paragraph{From finding to deciding, with one four-cycle.}
Cornelissen, Gilani, and Patro~\cite{CGP26} reduce finding a subgraph to deciding whether it is
present, at a constant-factor cost, for inputs without a promise. We need a reduction that applies
under our promise that the input contains at most one rectangle, so we use vertex masks. For
$s\in\{0,1\}^{2n}$, delete every edge with an endpoint $w$ such that $s_w=0$. A masked input still
has at most one rectangle, and if $C$ is the unique rectangle of $x$, the masked input contains a
rectangle exactly when $s$ keeps the four vertices of $C$. Run the decision algorithm coherently on
a uniform superposition of masks, kick its answer back as a phase $(-1)^{\prod_{w\in V(C)}s_w}$, and
apply a Hadamard transform to the mask register. The amplitude of the indicator of the four
vertices of $C$ is
\[
  \E_s\Bigl[(-1)^{\sum_{w\in V(C)}s_w}(-1)^{\prod_{w\in V(C)}s_w}\Bigr]=-2\cdot2^{-4}=-\tfrac18,
\]
since the parity alone has mean zero, and when the product is $1$ the parity is even. Amplifying
the decision algorithm to error $\eta=2^{-14}$ moves the state on each mask by at most
$2\sqrt\eta=1/64$, so the actual amplitude is at least $1/8-1/64=7/64$ in absolute value, and the
finder succeeds with probability at least $49/4096$ using $O(t)$ queries. The complete proof of
\cref{thm:lower} is in \cref{sec:distributions,sec:stars,sec:query,sec:finding}.

\subsection{The upper bound}\label{sec:overview-upper}

\paragraph{The earlier algorithm.}
Childs and Kothari~\cite[Theorem~4.12]{CK12} first accept every graph with more than $cN^{3/2}$
edges, for a suitable constant $c$, since such a graph has a four-cycle. They then group the
vertices into classes of degree between $2^j$ and $2^{j+1}$, and within each class they use Grover
search for a vertex on a four-cycle. To check a vertex $v$ of degree about $2^j$, they first find
its neighbors among the $N$ entries of its row by Grover search, with $O(\sqrt{N2^j})$ queries.
They then search the $N$ vertices for one adjacent to two neighbors of $v$; checking a vertex is
itself a search over its $2^j$ pairs with the neighbors of $v$, so this step also costs
$O(\sqrt N\cdot\sqrt{2^j})=O(\sqrt{N2^j})$ queries.
If the class has $\kappa$ vertices, preparing a superposition over them costs $O(N/\sqrt\kappa)$
queries, and $O(\sqrt\kappa)$ rounds of amplitude amplification give $O(N+\sqrt{N2^j\kappa})$
queries; since $2^j\kappa=O(N^{3/2})$, this is $O(N^{5/4})$. The logarithmic factors come from the
number of degree classes and from reducing the error of the nested subroutines.

\paragraph{Extended learning graphs.}
We use the extended learning graphs of Carette, Laurière, and Magniez~\cite{CLM17}. Such a graph is
a rooted acyclic directed graph whose vertices are labelled by sets of pairs: the root by
$\emptyset$, and each arc \emph{loads} one pair, which the label of its head adds to that of its
tail. Each arc $\alpha$ has a weight $w^0_x(\alpha)\ge0$ for each negative input $x$ (no
four-cycle) and a weight $w^1_y(\alpha)\ge0$ for each positive input $y$, and each positive $y$
sends a unit flow $p_y$ from the root to vertices whose labels contain a four-cycle of $y$. The two
weights must agree where the inputs first separate: $w^0_x(\alpha)=w^1_y(\alpha)$ whenever $x$ and
$y$ agree on the label of the tail of $\alpha$ and differ at the pair it loads. If
$\sum_\alpha w^0_x(\alpha)\le C_0$ for every negative $x$ and
$\sum_\alpha p_y(\alpha)^2/w^1_y(\alpha)\le C_1$ for every positive $y$, then some algorithm makes
$O(\sqrt{C_0C_1})$ queries~\cite[Theorem~3.3]{CLM17}. The proof builds a solution of the dual
adversary bound~\cite{Rei11,LMRSS11} from the weights and the flows, and the dual solution is
turned into an algorithm directly, so there are no nested searches whose errors must be reduced,
and no degree classes.

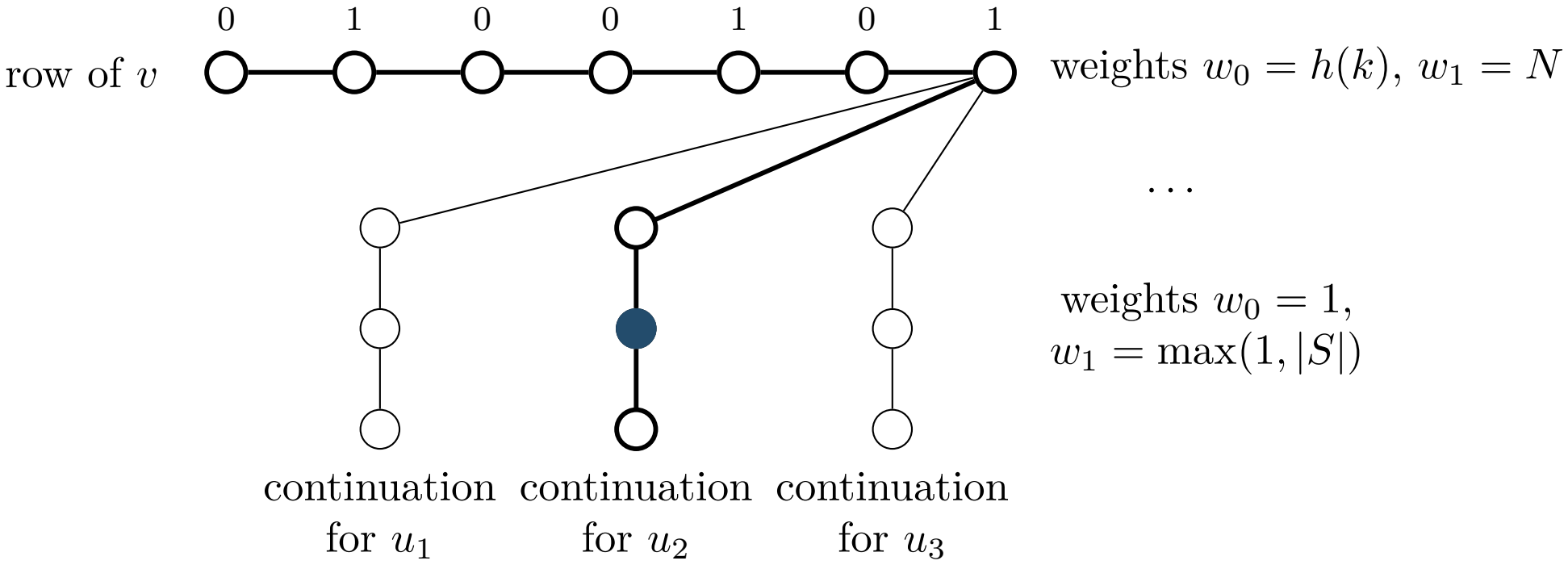
\begin{figure}[t]
\centering
\begin{tikzpicture}[x=1.05cm,y=0.75cm,nd/.style={circle,draw=black,fill=white,minimum size=3.2mm,inner sep=0pt},
  pnd/.style={nd,line width=1.1pt},fnd/.style={nd,fill=figureblue,draw=figureblue}]
  \foreach \i in {1,...,7} {\node[pnd] (r\i) at (\i,0) {};}
  \foreach \i/\j in {1/2,2/3,3/4,4/5,5/6,6/7} {\draw[line width=1.1pt] (r\i) -- (r\j);}
  \foreach \i/\b in {1/0,2/1,3/0,4/0,5/1,6/0,7/1} {\node[font=\scriptsize,above=1pt of r\i] {$\b$};}
  \node[figure text,anchor=east] at (0.6,0) {row of $v$};
  \node[figure text,anchor=west] at (7.3,0.05) {weights $w_0=h(k)$, $w_1=N$};
  \foreach \c/\x in {1/2.2,2/4.2,3/6.2} {
    \foreach \k in {1,2,3} {\node[nd] (c\c\k) at (\x,-1.1*\k-0.6) {};}
    \draw (c\c1) -- (c\c2) -- (c\c3);
  }
  \draw (r7) -- (c11); \draw (r7) -- (c21); \draw (r7) -- (c31);
  \node[pnd] at (c21) {};\node[fnd] at (c22) {};\node[pnd] at (c23) {};
  \draw[line width=1.1pt] (r7) -- (c21) -- (c22) -- (c23);
  \node[figure text,anchor=north] at (2.2,-4.2) {continuation\\for $u_1$};
  \node[figure text,anchor=north] at (4.2,-4.2) {continuation\\for $u_2$};
  \node[figure text,anchor=north] at (6.2,-4.2) {continuation\\for $u_3$};
  \node[figure text,anchor=west] at (7.3,-2.8) {weights $w_0=1$,\\ $w_1=\max(1,|S|)$};
  \node[font=\small] at (8.4,-1.3) {$\cdots$};
\end{tikzpicture}
\caption{The strategy for one vertex $v$, drawn for a row of seven entries with three ones, so the
neighborhood $S$ of $v$ has three vertices. Each circle is a query, an arc of the learning graph.
The row of $v$ is read once (top, with the answers of one input); then for each vertex $u\ne v$ a
continuation queries $\{u,w\}$ for the vertices $w\in S\setminus\{u\}$, here three of them. A
negative input visits every query on the paths its answers dictate, in every continuation. A
positive input sends its flow only along the thick path: the row of $v$ and the continuation for
one vertex $u_2$ that is opposite $v$ on a four-cycle. The filled query is where, in the case
drawn, a negative input with the same row first separates from the positive one; there the two
weights agree.}
\label{fig:strategy}
\end{figure}

\paragraph{Our learning graph.}
A graph has a four-cycle exactly when two distinct vertices $v$ and $u$ have two common neighbors;
$v$ and $u$ are then opposite on the cycle. The learning graph searches for such a pair
(\cref{fig:strategy}). From the root, $N$ paths read the rows: the path for $v$ queries $\{v,w\}$
for every $w\ne v$ in a fixed order, and so learns the neighborhood $S$ of $v$. At its end it
branches into a continuation for each $u\ne v$ and each possible neighborhood $S$ of $v$, since the
graph cannot depend on the input; an input uses only the continuations for its own $S$. The
continuation for $(S,u)$ queries $\{u,w\}$ for $w\in S\setminus\{u\}$ in a fixed order, and stops
at the second edge found, which
certifies a four-cycle with $v$ and $u$ opposite. In this way every pair $(v,u)$ is tested for
being opposite on a four-cycle, and the tests of $(v,u)$ and $(v,u')$ share the reading of the
neighbors of $v$. Each arc loads the pair it queries. A negative input $x$ visits, that is, pays
for, every query that a test would make on $x$: all $N$ rows, and after the row of $v$ the $N-1$
continuations for the neighborhood that $x$ gives $v$, each to its end, since $v$ and $u$ have at
most one common neighbor in $x$. A positive input $y$ sends its flow along one path: the row of $v$ and the continuation for $u$, for
one pair $(v,u)$ of opposite vertices of a four-cycle of $y$. As in the sparse loading of Carette,
Laurière, and Magniez~\cite[Lemma~3.8]{CLM17}, the weights depend on the answers. Write
$x_\alpha$ for the answers of $x$ on the label of the tail of $\alpha$, the pairs read before
$\alpha$, and let $w_0(\alpha,\sigma),w_1(\alpha,\sigma)>0$ for each arc $\alpha$ and each string
$\sigma$ of answers on that label. Then $x$ has the weight $w_{x_e}(\alpha,x_\alpha)$ on each arc
$\alpha$ it visits, where $e$ is the pair that $\alpha$ queries, and $y$ has the weight
$w_{1-y_e}(\alpha,y_\alpha)$. Where $x$ and $y$ first separate, $x_\alpha=y_\alpha$ and
$x_e=1-y_e$, so the two weights agree, for any choice of $w_0$ and $w_1$. So $x$ pays the sum of
$w_{x_e}(\alpha,x_\alpha)$ over the arcs it visits, and $y$ pays the sum of
$1/w_{1-y_e}(\alpha,y_\alpha)$ along its path.

\paragraph{Weights.}
In the row of $v$, after $k$ edges have been found, we give the answers weights $w_0=h(k)$ and
$w_1=N$, where
\[
  h(k)=\frac{(\lambda+k)(\lambda+k+1)}{\lambda},\qquad\text{so that}\qquad
  \frac1{h(k)}=\lambda\Bigl(\frac1{\lambda+k}-\frac1{\lambda+k+1}\Bigr)
\]
for a parameter $\lambda\ge1$. A positive input pays $1/N$ for each of at most $N$ zeros, and for its
ones the telescoping sum $\sum_k1/h(k)\le1$, so at most $2$ in all, whatever the degree of $v$.
Carette, Laurière, and Magniez~\cite[Lemma~3.8]{CLM17} use $w_0=3(k+1)\log(N+1)$ and
$w_1=3N\log(N+1)$; with $h$ the positive cost telescopes instead of being a harmonic sum, which
avoids the logarithm. A negative input pays at most $h(d_v)=O(\lambda+d_v^2/\lambda)$ for each zero and $N$ for each of its
$d_v$ ones, so $O(N\lambda+Nd_v^2/\lambda)$ for the row of $v$, since $d_v\le\lambda+d_v^2/\lambda$.
In the continuations the weights are $w_0=1$ and $w_1=\max(1,|S|)$, where $|S|=d_v$ for the input
being charged: a negative input has at most one
common neighbor of $v$ and $u$, so it pays at most $2d_v$ per continuation and $O(Nd_v)$ for all the
continuations of $v$, which the same inequality absorbs. A positive input pays at most $3$ in its
continuation. Altogether
\[
  C_0=O\Bigl(N^2\lambda+\frac N\lambda\sum_vd_v^2\Bigr),\qquad C_1\le5.
\]
If $\sum_vd_v^2\le ND^2$ on negative inputs, then $\lambda=D$ gives $C_0=O(N^2D)$ and $O(N\sqrt D)$
queries. Without a promise, every four-cycle-free graph has $\sum_vd_v(d_v-1)\le N(N-1)$, by the
counting argument of the introduction, and $\sum_vd_v\le N(N-1)$, so $\sum_vd_v^2\le2N(N-1)$, and
$D=\sqrt{2N}$ gives $O(N^{5/4})$.

With these weights the bound $O(N^{5/4})$ is the best possible: on the incidence graph of a projective
plane, every one of the $N(N-1)$ continuations has about $\sqrt{N/2}$ nodes of weight at least $1$,
so the continuations alone cost $C_0=\Omega(N^{5/2})$, while every positive input pays at least $2$
for the two edges found in its continuation. The complete proof of \cref{thm:upper} is in
\cref{sec:upper}.

\label{page:overview-end}

\section{Preliminaries}\label{sec:preliminaries}

\subsection{Graphs and the query model}

All graphs are simple and undirected. For a graph $G$ and a vertex $v$, $N_G(v)$ is the set of
neighbors of $v$ and $d_v=|N_G(v)|$ its degree. 
For a finite set $X$, $\binom X2$ is the set of its two-element subsets.

\begin{lemma}[Four-cycles and common neighbors]\label{lem:common}
A graph contains a four-cycle if and only if two distinct vertices $v,u$ have two distinct
common neighbors. In particular, in a graph without a four-cycle, two distinct vertices have at
most one common neighbor.
\end{lemma}

\begin{proof}
If $a,b,c,d$ is a four-cycle, then $a\ne c$ have the distinct common neighbors $b$ and $d$.
Conversely, if $v\ne u$ have distinct common neighbors $a$ and $b$, then $v,a,u,b$ is a
four-cycle: $v\ne a$, $v\ne b$, $u\ne a$ and $u\ne b$ because graphs have no loops.
\end{proof}

\paragraph{Query algorithms.}
An input is a string $x\in\{0,1\}^I$ over a finite index set $I$. For a graph on $[N]$, the index
set is $\binom{[N]}2$ and $x_{\{u,v\}}=1$ exactly when $uv$ is an edge. A quantum query algorithm
with $t$ queries consists of a finite-dimensional workspace, an initial state, $t+1$ unitaries
that do not depend on the input, interleaved with $t$ applications of the oracle $O_x:\lvert
e,b\rangle\mapsto\lvert e,b\oplus x_e\rangle$ (tensored with the identity on the rest of the
workspace), and a final measurement in the computational basis followed by a classical readout.
It \emph{decides} a Boolean function $g$ on a set $X\subseteq\{0,1\}^I$ with error $\eps$ if it
outputs $g(x)$ with probability at least $1-\eps$ for every $x\in X$. The bounded-error query
complexity is the least $t$ for which an algorithm with $t$ queries decides $g$ on $X$ with error
$1/3$. If the index $e$ is known to read $0$ on all of $X$, the oracle acts as the identity on the
basis states with index $e$, so an algorithm for $X$ may be assumed not to query $e$ (redirect
such a query to another index with the answer register in $(\lvert0\rangle+\lvert1\rangle)/\sqrt2$,
which the oracle leaves unchanged, keeping $e$ and the answer bit in the workspace); the proof of
\cref{thm:lower} uses this for the pairs inside a part of a bipartite graph.

\subsection{Comparison of computations and conditional resampling}\label{sec:prelim-cgz}

We use the framework of Cornelissen, Gilani, and Zhou~\cite[Sections~3.2 and 4]{CGZ26}. Fix a
finite set $I$ of coordinates and a probability distribution $\rho$ on $\{0,1\}^I$ with support
$\supp\rho$. For a finite-dimensional Hilbert space $W$ (a workspace), a \emph{function} is a map
$f:\supp\rho\to W$, and we write
\[
  \ip fg=\E_{x\sim\rho}\ip{f(x)}{g(x)},\qquad\norm f^2=\E_{x\sim\rho}\norm{f(x)}^2,\qquad
  \norm f_\infty=\max_{x\in\supp\rho}\norm{f(x)}.
\]
In~\cite{CGZ26}, $f$ is the joint vector $\sum_x\sqrt{\rho(x)}\,f(x)\otimes\lvert x\rangle$ and
$f(x)$ is its workspace vector at $x$. The states $\psi_x^t$ of an algorithm after $t$ queries
form such a function, $\psi^t\colon x\mapsto\psi_x^t$, with $\norm{\psi^t}=1$. The estimates below
are stated for every function, because the proofs apply them to parts and averages of $\psi^t$.
The operators below act on the input argument and as the
identity on $W$, and all estimates hold for every finite-dimensional $W$. The phase operator is
$(Q_ef)(x)=(-1)^{x_e}f(x)$. For a coordinate $i$, the conditional expectation
$(E_if)(x)=\E_{X\sim\rho}[f(X)\mid X_{I\setminus\{i\}}=x_{I\setminus\{i\}}]$ and the
\emph{conditional difference} $D_i=I-E_i$ are complementary orthogonal projections, and
$\norm{D_if}^2$ is the conditional variance of $f$ in the coordinate $i$, averaged over the
other coordinates. Concretely, if $x^0,x^1\in\supp\rho$ differ only in the coordinate $i$, with
$x^0_i=0$ and $\rho(x^1)/\rho(x^0)=q/(1-q)$, the pair contributes
\begin{equation}\label{eq:pair-variance}
  \rho(x^0)\norm{q\bigl(f(x^0)-f(x^1)\bigr)}^2+\rho(x^1)\norm{(1-q)\bigl(f(x^1)-f(x^0)\bigr)}^2
  =q\,\rho(x^0)\norm{f(x^1)-f(x^0)}^2
\end{equation}
to $\norm{D_if}^2$, because $E_i$ replaces both $f(x^0)$ and $f(x^1)$ by $(1-q)f(x^0)+qf(x^1)$. For weights $w_i\ge0$ and
$R>0$, put $H=\sum_iw_iD_i$ and define the \emph{averaging operator} $F=(I+H/R)^{-1}$. We write
$A\preceq B$ when $B-A$ is positive semidefinite.

\begin{lemma}[{\cite[Lemma~4.2]{CGZ26}}]\label{lem:averaging}
For every distribution $\rho$, weights $w\ge0$ and $R>0$: $F$ is self-adjoint and
$0\preceq F^2\preceq F\preceq I$; $F1=1$; $\norm{Ff}_\infty\le\norm f_\infty$; if $H\preceq H'$
and $F'=(I+H'/R)^{-1}$, then $F'^2\preceq F'\preceq F$; $[B,F]=R^{-1}F[H,B]F$ for every operator
$B$ on the input argument; and $\ip{Ff}{HFf}\le(R/4)\norm f^2$.
\end{lemma}

In particular $\norm{Ff}\le\norm f$. The comparison theorem uses two distributions, a negative
one $\rho^-$ and a positive one $\rho^+$, on the same coordinates. The positive distribution may
carry a hidden label: it is a distribution on pairs $(a,y)$, and the oracle reads only $y$. A map
$\Upsilon$ from functions on $\supp\rho^-$ to functions on $\supp\rho^+$ is \emph{local} if
$(\Upsilon f)(a,y)=\sum_xc(a,y,x)f(x)$ for some coefficients, and it \emph{preserves constants}
if $\Upsilon1=1$, that is $\sum_xc(a,y,x)=1$ for every $(a,y)$. We write $Q^+_e$ for the phase
operator on positive inputs.

\begin{theorem}[{Comparison of computations~\cite[Theorem~4.1]{CGZ26}}]\label{thm:comparison}
Let $\Upsilon$ be local and preserve constants. Suppose there are $\alpha_e,\beta_e\ge0$ such
that for every coordinate $e$, every finite-dimensional $W$ and every function $f$ on
$\supp\rho^-$,
\[
  \norm{(Q^+_e\Upsilon-\Upsilon Q_e)f}^2\le\alpha_e\norm f^2+\beta_e\norm f_\infty^2 .
\]
Let $\mathrm{Good}$ be a relation between positive inputs and outputs, and suppose a nonadaptive classical
procedure, reading $\ell$ coordinates chosen as a function of $o$, accepts every output $o$ with $\mathrm{Good}(y,o)$ on every positive
input $y$ in the support, and rejects every output on every input in $\supp\rho^-$. Then every algorithm making $t$
queries, with average success probability $\sigma$ under $\rho^+$, satisfies
\[
  \sqrt\sigma\le(t+\ell)\Bigl(\max_e\alpha_e+\sum_e\beta_e\Bigr)^{1/2}.
\]
\end{theorem}

\paragraph{Conditioned Bernoulli distributions.}
Let $\mathcal F$ be a family of nonempty subsets of $I$ (the forbidden sets) and $0<p\le1/2$.
Let $\nu$ be the product distribution with $\nu(x_i=1)=p$ for every $i$, and let $\mu$ be $\nu$
conditioned on the event that no forbidden set is all ones~\cite[(4.11)]{CGZ26}. This event
contains the all-zero string, so $\mu$ is well defined. Two coordinates $i\ne j$
\emph{interact} at $x$, written $A_{ij}(x)=1$, if some $S\in\mathcal F$ contains both and $x$ is
$1$ on $S\setminus\{i,j\}$~\cite[(4.16)]{CGZ26}. An event is \emph{increasing} if it is preserved
by changing coordinates from $0$ to $1$.

\begin{lemma}[Domination]\label{lem:domination}
For every increasing event $\mathcal U$, $\mu(\mathcal U)\le\nu(\mathcal U)$.
\end{lemma}

\begin{proof}
This is~\cite[Lemma~5.2]{CGZ26}, proved there by a coupling; it also follows from Harris's
inequality. The event $A$ that no forbidden set is all
ones is decreasing, so Harris's inequality~\cite{Harris60} gives $\nu(\mathcal U\cap A)\le\nu(\mathcal U)\nu(A)$, that is $\mu(\mathcal U)\le\nu(\mathcal U)$.
\end{proof}

For $B\subseteq I$ put $L_B=\sum_{i\in B}D_i$ and $N_{i,B}(x)=\sum_{j\in B\setminus\{i\}}A_{ij}(x)$.
The following two lemmas are~\cite[Lemmas~4.5 and~4.6]{CGZ26}. The first assumes $b\le1$
in~\cite{CGZ26}; for $b\ge1$ its conclusion holds trivially, since $\ip{D_if}{F_BD_if}\le\norm
f^2\le\norm f_\infty^2$ for each $i$. We need $b\ge1$: \cref{sec:finding} uses $b=K_3n^{-7}$, with the constant
$K_3=2\cdot24!\cdot10^{48}$, for every $n\ge10^6$, and this $b$ exceeds $1$ for $n<2\cdot10^{10}$.

\begin{lemma}[{A common block~\cite[Lemma~4.5]{CGZ26}}]\label{lem:block-cgz}
Let $B\subseteq I$, and let $G_B$ be an event determined by the coordinates outside $B$ with
$\mu(\overline{G_B})\le b$. Suppose $d\ge0$, $pd\le1/10$, and $N_{i,B}(x)\le d$ for every $i\in B$
and every $x\in\supp\mu\cap G_B$. Let $R>0$ and $F_B=(I+L_B/R)^{-1}$. Then every function $f$
satisfies
\[
  \sum_{i\in B}\ip{D_if}{F_BD_if}\le3R\norm f^2+|B|\,b\,\norm f_\infty^2 .
\]
\end{lemma}

\begin{lemma}[{Moving a difference~\cite[Lemma~4.6]{CGZ26}}]\label{lem:move-cgz}
Let $H=\sum_jw_jD_j$ with $w_j\ge0$ and $\sum_jw_j\le\bar w$, and fix a coordinate $i$. Let $G$
be an event with $\mu(\overline G)\le b$ such that $\sum_{j\ne i}w_jA_{ij}(x)\le d$ for every
$x\in\supp\mu\cap G$, where $0\le d\le\bar w$ and $pd\le2/5$. Then for $R\ge1$ and
$F=(I+H/R)^{-1}$, every function $f$ satisfies
\[
  \norm{D_iFf}^2\le4\norm{FD_if}^2+\frac pR\norm f^2+\frac{64p^2\bar w^2b}{R^2}\norm f_\infty^2 .
\]
\end{lemma}

\begin{lemma}[{\cite[(4.14), (4.15) and (5.33)]{CGZ26}}]\label{lem:ke}
Let $K_e=[D_e,Q_e]$. For a conditioned Bernoulli distribution, $\norm{K_ef}\le2\sqrt p\,\norm f$,
$\norm{K_ef}_\infty\le2\norm f_\infty$, and $\norm{[D_i,K_e]f}\le2p\norm f$ for $i\ne e$. For
every distribution, weights $w\ge0$ and $R>0$, $[Q_e,F]=(w_e/R)\,FK_eF$.
\end{lemma}

The bound on $[D_i,K_e]$ is derived in~\cite[Section~5]{CGZ26} for the distribution used there;
the derivation, from $[D_i,K_e]=[[D_i,D_e],Q_e]$ and~\cite[(4.17)]{CGZ26}, applies to every
conditioned Bernoulli distribution.

\subsection{The dual adversary bound}

Let $X_0,X_1\subseteq\{0,1\}^I$ be disjoint nonempty sets, the negative and the positive inputs.

\begin{theorem}[{Dual adversary bound~\cite{Rei11,LMRSS11}}]\label{thm:dual}
Suppose that real vectors $a_{x,e}$ for $x\in X_0$ and $b_{y,e}$ for $y\in X_1$, indexed by
$e\in I$, satisfy $\sum_{e:\,x_e\ne y_e}\ip{a_{x,e}}{b_{y,e}}=1$ for all $x\in X_0$ and $y\in X_1$.
If $\sum_e\norm{a_{x,e}}^2\le C_0$ for every $x\in X_0$ and $\sum_e\norm{b_{y,e}}^2\le C_1$ for
every $y\in X_1$, then some algorithm with at most $2\cdot8192\,(1+\sqrt{C_0C_1})$ queries
decides whether its input, promised to lie in $X_0\cup X_1$, lies in $X_1$, with error at most
$1/16$.
\end{theorem}

This is the vector form of the bound for boolean functions~\cite[Lemma~2.1]{Rei11}, with separate
bounds on the two sides. Let $s=(C_0/C_1)^{1/4}$. Rescaling the vectors $a_{x,e}$ by $1/s$ and
$b_{y,e}$ by $s$ keeps the constraint and gives a dual solution in which both families have
squared norms at most $c=\sqrt{C_0C_1}$. The constraint and the Cauchy--Schwarz inequality give
$c\ge1$, so the bound is never below a constant. Reichardt gives $O(c)$ queries; the explicit
count is proved in the library~\cite{LeeQQC26}. The library
converts such a dual solution into an algorithm with error $1/16$ and at most $8192(1+c)$ queries
to its value oracle, which exchanges $\lvert e,\bot\rangle$ and $\lvert e,x_e\rangle$; one such
query is simulated by two queries to $O_x$, which gives the factor $2$ (\cref{app:lean}).

\section{The hard distributions and the local map}\label{sec:distributions}

This section defines the input distributions of the lower bound and proves the properties of the
local map $T_C$ used in \cref{sec:query}. Throughout the lower bound, $n\ge2$, the rows and the
columns are two copies of $[n]$, and the coordinates are the $m=n^2$ \emph{edge slots} $I=[n]\times[n]$. The slot $i$ is
\emph{filled} in $x\in\{0,1\}^I$ if $x_i=1$, that is, if it is an edge of the bipartite graph of
$x$. A slot $(u,v)$ has the row $u$ and the column $v$ as its endpoints. A \emph{rectangle} is a
pair of rows and a pair of columns, $C=\{a,a'\}\times\{b,b'\}$ with $a\ne a'$ and $b\ne b'$; we
identify it with its four slots and write $V(C)$ for its four vertices. The rectangle $C$ is
\emph{present} in $x$ if its four slots are filled. We write $\cC$ for the set of
rectangles. For a vertex $w$, its \emph{star} $\mathrm{st}(w)$ is the set of the $n$ slots at $w$.

\subsection{Rectangles}

\begin{lemma}[Rectangles]\label{lem:rectangles}
Let $n\ge2$.
\begin{enumerate}[label=(\alph*)]
\item The four-cycles of the bipartite graph with edge set $\{i:x_i=1\}$ correspond one to one,
  as edge sets, to the rectangles present in $x$.
\item $|\cC|=M:=\binom n2^2$, and a rectangle is determined by its four slots.
\item For a rectangle $C$, exactly $4(n-2)^2$ rectangles share exactly one slot with $C$ and
  exactly $4(n-2)$ share exactly two slots. A rectangle sharing three slots with $C$ is $C$. Two
  rectangles that both contain slots $(u,v)$ and $(u',v')$ with $u\ne u'$ and $v\ne v'$ are equal.
\item For a slot $e=(u,v)$, exactly $(n-1)^2$ rectangles contain $e$. Among them, a slot
  $(u,v')$ with $v'\ne v$ lies in $n-1$, a slot $(u',v)$ with $u'\ne u$ lies in $n-1$, and a
  slot $(u',v')$ with $u'\ne u$ and $v'\ne v$ lies in exactly one.
\item Let $\cB_u$ be the set of rectangles containing the row $u$ but not the column $v$, and
  $\cB_v$ the set containing $v$ but not $u$. Then $|\cB_u|,|\cB_v|\le n^3/2$. A slot $(u,v')$
  with $v'\ne v$ lies in $(n-1)(n-2)$ rectangles of $\cB_u$, a slot $(u',v')$ with $u'\ne u$ and
  $v'\ne v$ lies in $n-2$ of them, and symmetrically for $\cB_v$. A rectangle containing both $u$
  and $v$ contains $e$.
\end{enumerate}
\end{lemma}

\begin{proof}
(a) A four-cycle of a bipartite graph alternates between the parts, so it is $a,b,a',b'$ with
rows $a\ne a'$ and columns $b\ne b'$, and its edge set is $\{a,a'\}\times\{b,b'\}$. Conversely
the four edges of a present rectangle form such a cycle. (b) A rectangle is a pair of rows and a
pair of columns, and these are the projections of its slots. (c) Two rectangles share
$|\text{rows}\cap\text{rows}'|\cdot|\text{columns}\cap\text{columns}'|$ slots, a product of two
numbers in $\{0,1,2\}$. Exactly $2(n-2)$ pairs share exactly one element with a given pair, and
one pair shares two. So $(2(n-2))^2$ rectangles share one slot, $2(n-2)+2(n-2)$ share two, and
three shared slots force both factors to be $2$. If both rectangles contain $(u,v)$ and
$(u',v')$, their rows are $\{u,u'\}$ and their columns $\{v,v'\}$. (d) A rectangle through $e$ is
determined by a second row and a second column. Fixing $(u,v')$ leaves the second row, fixing
$(u',v)$ leaves the second column, and fixing $(u',v')$ leaves nothing. (e) A rectangle of
$\cB_u$ is determined by a second row ($n-1$ choices) and two columns other than $v$
($\binom{n-1}2$ choices), so $|\cB_u|\le n^3/2$. Fixing $(u,v')$ leaves the second row and a
second column other than $v,v'$; fixing $(u',v')$ leaves a second column other than $v,v'$. The
last claim holds because the slots of a rectangle are all pairs of a row and a column of it.
\end{proof}

\subsection{The input distributions}

Fix a density $0<p\le1/2$. Let $\nu$ be the product distribution on $\{0,1\}^I$ with
$\nu(x_i=1)=p$, and let $\mu$ be $\nu$ conditioned on the event that no rectangle is present.
This is the conditioned Bernoulli distribution whose forbidden sets are the rectangles, so
\cref{lem:domination,lem:block-cgz,lem:move-cgz,lem:ke} apply to it, and two slots interact at
$x$ exactly when some rectangle contains both and has its other two slots filled in $x$.

For a rectangle $C$, write an input as $(z,J)$, where $z\in\{0,1\}^{I\setminus C}$ gives the
coordinates outside $C$ and $J\subseteq C$ is the set of slots of $C$ that are filled. Let $G_C$
be the event, depending only on $z$, that $(z,C)$ has $C$ as its only present rectangle.
\begin{definition}[The distributions]\label{def:distributions}
The \emph{negative distribution} is $\mu$. For a rectangle $C$, the \emph{planted distribution}
$\mu_C$ is $\nu$ conditioned on the event that $C$ is the only rectangle present. Equivalently,
$\mu_C$ samples $z$ from the product distribution on $I\setminus C$ conditioned on $G_C$ and
outputs $(z,C)$. The \emph{positive distribution} $\mu^+$ chooses $C$ uniformly from $\cC$ and
then $y\sim\mu_C$; it is a distribution on pairs $(C,y)$, and the oracle reads only $y$.
\end{definition}

The event that $C$ is the only rectangle present has positive probability, since it contains
$(0,C)$, the input whose only edges are those of $C$. Let $Z=\nu(\text{no rectangle present})$,
$Z_C=\nu(G_C)$ and $r_C=Z/((1-p)^4Z_C)$; we show in \cref{lem:masses} that $r_C$ is the ratio of
the planted mass of $(z,C)$ to the negative mass of $(z,\varnothing)$.

\begin{lemma}[Planting]\label{lem:planting}
For every rectangle $C$, $\mu(G_C)\ge1-4(n-1)^2p^3-4(n-1)p^2$.
\end{lemma}

\begin{proof}
Let $x\in\supp\mu$ with $x\notin G_C$. Then filling the slots of $C$ creates a rectangle
$C'\ne C$. Since $x$ has no rectangle, $C'$ shares a slot with $C$, and all slots of $C'$
outside $C$ are filled in $x$. So $x$ lies in the event $\mathcal U$ that some rectangle $C'\ne C$
sharing a slot with $C$ has all its slots outside $C$ filled. This event is increasing, so
\cref{lem:domination} gives $\mu(\overline{G_C})\le\mu(\mathcal U)\le\nu(\mathcal U)$. By \cref{lem:rectangles}(c),
$C'$ shares one or two slots with $C$; the union bound over the $4(n-2)^2$ rectangles of the first
kind, each with three slots outside $C$, and the $4(n-2)$ of the second kind, each with two, gives
$\nu(\mathcal U)\le4(n-2)^2p^3+4(n-2)p^2\le4(n-1)^2p^3+4(n-1)p^2$.
\end{proof}

\begin{lemma}[Masses]\label{lem:masses}
Let $C$ be a rectangle.
\begin{enumerate}[label=(\alph*)]
\item $\supp\mu$ is the set of inputs with no rectangle, and $\supp\mu_C=\{(z,C):z\in G_C\}$. For
  $z\in G_C$ and every proper subset $J\subsetneq C$, the input $(z,J)$ lies in $\supp\mu$.
\item $\mu(G_C)=(1-p^4)Z_C/Z$, and $\mu_C(z,C)=r_C\,\mu(z,\varnothing)$ for every $z\in G_C$. Hence
  $r_C=(1-p^4)/\bigl((1-p)^4\mu(G_C)\bigr)$.
\item If $np\ge1$ and $1000n^2p^3\le1$, then $r_C\le17$.
\end{enumerate}
\end{lemma}

\begin{proof}
(a) The first two claims are the definitions. If $(z,J)$ with $J\subsetneq C$ had a present
rectangle, it would be present in $(z,C)$ too, so it would be $C$, which is not present in
$(z,J)$. (b) Write $\nu'$ for the product distribution on $I\setminus C$, so
$\nu(z,J)=\nu'(z)p^{|J|}(1-p)^{4-|J|}$. Since $G_C$ depends only on $z$, the event that $C$ is the
only rectangle has probability $p^4Z_C$, and $\mu_C(z,C)=\nu'(z)/Z_C$ for $z\in G_C$. Also
$\mu(z,\varnothing)=\nu'(z)(1-p)^4/Z$, which gives the mass identity. By (a), for $z\in G_C$ the
inputs $(z,J)$ with $J\subsetneq C$ lie in $\supp\mu$, while $(z,C)$ does not, so
$\mu(G_C)=Z^{-1}\sum_{z\in G_C}\nu'(z)(1-p^4)=(1-p^4)Z_C/Z$. (c) Here $4(n-1)^2p^3\le4n^2p^3\le
1/250$ and $4(n-1)p^2\le4n^2p^3/(np)\le1/250$, so $\mu(G_C)\ge124/125$ by \cref{lem:planting}.
Since $p\le1/2$, $(1-p)^4\ge1/16$, and (b) gives $r_C\le16\cdot125/124\le17$.
\end{proof}

\subsection{The local map}

For a rectangle $C$, a function $f$ on $\supp\mu$, and $y=(z,C)\in\supp\mu_C$, put
$f_0(y)=f(z,\varnothing)$ and $f_i(y)=f(z,\{i\})$ for $i\in C$; these are functions on
$\supp\mu_C$ by \cref{lem:masses}(a). Define
\[
  T_Cf=f_0+\sum_{i\in C}(f_i-f_0)=\sum_{i\in C}f_i-3f_0 .
\]
Norms of functions on $\supp\mu_C$ are taken under $\mu_C$, and norms of $f$ under $\mu$. The map
and the next lemma are the analogues for rectangles of~\cite[(2.3) and Lemma~5.3]{CGZ26}.

\begin{lemma}[The local map]\label{lem:local}
For every rectangle $C$ and every function $f$ on $\supp\mu$:
\begin{enumerate}[label=(\alph*)]
\item $T_C$ is local and $T_C1=1$.
\item $\norm{f_0}^2\le r_C\norm f^2$, and $\norm{f_i-f_0}^2\le(r_C/p)\norm{D_if}^2$ for $i\in C$.
\item $\norm{T_Cf}^2\le5r_C\bigl(\norm f^2+p^{-1}\sum_{i\in C}\norm{D_if}^2\bigr)$ and
  $\norm{T_Cf}^2\le(25r_C/p)\norm f^2$.
\item If $e\notin C$, then $Q^+_eT_C=T_CQ_e$. If $e\in C$, then
  $(Q^+_eT_C-T_CQ_e)f=-2\sum_{i\in C\setminus\{e\}}(f_i-f_0)$, and hence
  $\norm{(Q^+_eT_C-T_CQ_e)f}^2\le(12r_C/p)\sum_{i\in C\setminus\{e\}}\norm{D_if}^2$.
\end{enumerate}
\end{lemma}

\begin{proof}
(a) The coefficients are $1$ four times and $-3$ once. (b) By \cref{lem:masses}(b),
\[
  \norm{f_0}^2=\sum_{z\in G_C}\mu_C(z,C)\norm{f(z,\varnothing)}^2
  =r_C\sum_{z\in G_C}\mu(z,\varnothing)\norm{f(z,\varnothing)}^2\le r_C\norm f^2 .
\]
For the second claim, the inputs
$x^0=(z,\varnothing)$ and $x^1=(z,\{i\})$ lie in $\supp\mu$ and differ only in $i$, with
$\mu(x^1)/\mu(x^0)=p/(1-p)$, since their other slots of $C$ are empty and $\mu$ is proportional
to $\nu$ on its support. By~\eqref{eq:pair-variance}, the pair contributes
$p\,\mu(z,\varnothing)\norm{f(z,\{i\})-f(z,\varnothing)}^2$ to $\norm{D_if}^2$, and distinct $z$
give disjoint pairs. Hence
\[
  \norm{f_i-f_0}^2=r_C\sum_{z\in G_C}\mu(z,\varnothing)\norm{f(z,\{i\})-f(z,\varnothing)}^2
  \le\frac{r_C}p\norm{D_if}^2 .
\]
(c) The first bound follows from (b) and
$\norm{g_0+g_1+\dots+g_4}^2\le5\sum_k\norm{g_k}^2$. The second follows from the first, since
$\norm{D_if}\le\norm f$ and $1+4/p\le5/p$. (d) At $y=(z,C)$ the five inputs agree with $y$ outside
$C$, which proves the first claim. For $e\in C$, we have $(Q^+_eT_Cf)(y)=-\sum_if_i+3f_0$ since
$y_e=1$, and $(T_CQ_ef)(y)=\sum_{i\ne e}f_i-f_e-3f_0$, since among the five inputs only
$(z,\{e\})$ has $e$ filled. The difference is $-2\sum_{i\ne e}f_i+6f_0$. The bound follows from
$\norm{g_1+g_2+g_3}^2\le3\sum_k\norm{g_k}^2$ and (b).
\end{proof}

\section{Averaging over stars}\label{sec:stars}

This section proves three estimates on averaging over the stars of a rectangle, which
\cref{sec:query} combines. For
$x\in\{0,1\}^I$ let $\deg_x(w)$ be the number of slots at the vertex $w$ that are filled in $x$, and
$\maxdeg(x)=\max_w\deg_x(w)$. Put $\Delta =\lceil4np\rceil$ and $c_0=4\ln4-3$, so $c_0\ge1$.

\begin{lemma}[Degree tail]\label{lem:degree-tail}
$\mu(\maxdeg(x)>\Delta )\le2n\,e^{-c_0np}$.
\end{lemma}

\begin{proof}
We follow~\cite[(5.17)]{CGZ26}. The event is increasing, so by \cref{lem:domination} it suffices
to bound its probability under $\nu$. For a vertex $w$, $\E_\nu4^{\deg_x(w)}=(1+3p)^n\le e^{3np}$, so Markov's inequality gives
$\nu(\deg_x(w)\ge4np)\le e^{3np}4^{-4np}=e^{-c_0np}$. If $\maxdeg(x)>\Delta $ then some vertex has
degree at least $4np$; the union bound over the $2n$ vertices finishes the proof.
\end{proof}

For a rectangle $C$ and a slot $j$, let $h_C(j)\in\{0,1,2\}$ be the number of endpoints of $j$
in $V(C)$, the number of the four stars of $C$ that contain $j$. Then $\sum_jh_C(j)=4n$.

\begin{lemma}[Interactions]\label{lem:interactions}
Let $i$ be a slot and $\Delta '\ge0$ an integer.
\begin{enumerate}[label=(\alph*)]
\item If $\maxdeg(x)\le \Delta '$, then $i$ interacts at $x$ with at most $3\Delta '^2$ slots $j\ne i$, and
  $\sum_{j\ne i}h_C(j)A_{ij}(x)\le6\Delta '^2$ for every rectangle $C$.
\item Let $i\in \mathrm{st}(w)$. If every vertex has degree at most $\Delta '$ in $x$ with the slots of $\mathrm{st}(w)$
  emptied, then $i$ interacts at $x$ with at most $\Delta '^2$ slots $j\in \mathrm{st}(w)\setminus\{i\}$. The
  hypothesis does not depend on the coordinates in $\mathrm{st}(w)$, so the bound holds for every setting of
  them.
\end{enumerate}
\end{lemma}

\begin{proof}
Write $i=(u,v)$. A slot $(u,v')$ in the same row interacts with $i$ only through the rectangle
$\{u,a\}\times\{v,v'\}$ for some row $a\ne u$ with $(a,v)$ and $(a,v')$ filled, a path of
length two from $v$ to $v'$ that avoids the star of $u$. There are at most $\Delta '$ choices of $a$
and then at most $\Delta '$ choices of $v'$, under the hypothesis of (a), and also under the hypothesis
of (b) with $w=u$, since the path uses no slot of $\mathrm{st}(u)$. Slots $(u',v)$ in the same column are
handled in the same way, which proves (b) for $w=v$. A slot $(u',v')$ disjoint from $i$
interacts with it only if $(u',v)$ and $(u,v')$ are filled, which leaves at most
$\deg_x(v)\deg_x(u)\le \Delta '^2$ choices. This proves the first claim of (a), and the second follows
from $h_C\le2$.
\end{proof}

\begin{lemma}[Parameters]\label{lem:params-basic}
If $np\ge1$ and $1000n^2p^3\le1$, then $\Delta \le5np$, $p\Delta^2\le1/10$, $6\Delta ^2\le4n$ and $6p\Delta^2\le2/5$.
\end{lemma}

\begin{proof}
$\Delta \le4np+1\le5np$. Then $p\Delta^2\le25n^2p^3\le1/40$ and $6p\Delta^2\le150n^2p^3\le3/20$. Finally
$np^2=n^2p^3/(np)\le1/1000$, so $6\Delta ^2\le150n\cdot np^2\le4n$.
\end{proof}

For a vertex $w$ and a rectangle $C$, let
\[
  L_w=\sum_{j\in \mathrm{st}(w)}D_j,\quad F_w=(I+L_w/R)^{-1},\quad
  H_C=\sum_{w\in V(C)}L_w=\sum_jh_C(j)D_j,\quad F_C=(I+H_C/R)^{-1}.
\]
These are the analogues of the averages of~\cite[(5.14)]{CGZ26}, and the next lemma is the analogue
of~\cite[(5.15) and Lemma~5.4]{CGZ26}. By \cref{lem:averaging}, $F_C1=1$, $\norm{F_Cf}\le\norm f$
and $\norm{F_Cf}_\infty\le\norm f_\infty$. In the rest of the lower bound we fix a number $b\ge\mu(\maxdeg(x)>\Delta )$ and put
$\tau=64p^2(4n)^2b$.

\begin{lemma}[Star estimates]\label{lem:star-estimates}
Assume $np\ge1$ and $1000n^2p^3\le1$, and let $R>0$. For every rectangle $C$, vertex $w$, slot
$i$ and function $f$:
\begin{align*}
&\text{(order)} && \norm{F_CD_if}^2\le\ip{D_if}{F_wD_if}\quad\text{if }w\in V(C),
  \text{ and }\ip{D_if}{F_wD_if}\ge0;\\
&\text{(block)} && \textstyle\sum_{j\in \mathrm{st}(w)}\ip{D_jf}{F_wD_jf}\le3R\norm f^2+nb\norm f_\infty^2;\\
&\text{(move)} && \norm{D_iF_Cf}^2\le4\norm{F_CD_if}^2+\frac pR\norm f^2
  +\frac\tau{R^2}\norm f_\infty^2\quad\text{if }R\ge1 .
\end{align*}
\end{lemma}

\begin{proof}
(order) If $w\in V(C)$, then $L_w\preceq H_C$, so $F_C^2\preceq F_C\preceq F_w$ by
\cref{lem:averaging}, and $\norm{F_Cg}^2=\ip g{F_C^2g}\le\ip g{F_wg}$ for $g=D_if$; also
$F_w\succeq0$. (block) Apply \cref{lem:block-cgz} with $B=\mathrm{st}(w)$ and $G_B$ the event that every
vertex has degree at most $\Delta $ once the slots of $\mathrm{st}(w)$ are emptied. This event is determined by
the coordinates outside $\mathrm{st}(w)$, and it contains the event $\maxdeg(x)\le \Delta $, so it fails with
probability at most $b$. By \cref{lem:interactions}(b), $N_{i,B}(x)\le \Delta ^2$ on it, and
$p\Delta^2\le1/10$ by \cref{lem:params-basic}. (move) Apply \cref{lem:move-cgz} with the weights $h_C$,
$\bar w=4n$, the event $\maxdeg(x)\le \Delta $ and $d=6\Delta ^2$; \cref{lem:interactions}(a) and
\cref{lem:params-basic} give the hypotheses $d\le4n$ and $pd\le2/5$.
\end{proof}

\section{The query bound}\label{sec:query}

This section proves that the comparison map $\Upsilon$ satisfies the criterion of
\cref{thm:comparison} with the bounds on $\alpha$ and $\beta$ stated in \cref{prop:query}. Fix
the queried slot $e=(u,v)$, let $\cA$ be the set of rectangles containing $e$, and let $\cB_u$,
$\cB_v$ be as in \cref{lem:rectangles}(e). By that lemma, every rectangle with a vertex in
$\{u,v\}$ lies in exactly one of $\cA$, $\cB_u$, $\cB_v$, and $h_C(e)$ is $2$, $1$, $1$ on them
and $0$ on the other rectangles.

\begin{lemma}[Rectangle sums]\label{lem:sums}
Assume $np\ge1$, $1000n^2p^3\le1$ and $R\ge1$. For every function $f$,
\begin{align}
S_\cA&:=\sum_{C\in\cA}\sum_{i\in C\setminus\{e\}}\norm{D_iF_Cf}^2
  \le\Bigl(36nR+\frac{3n^2p}R\Bigr)\norm f^2+780n^4b\norm f_\infty^2,\label{eq:sa}\\
S_{\cB_u}&:=\sum_{C\in\cB_u}\sum_{i\in C}\norm{D_iF_Cf}^2
  \le\Bigl(24n^2R+\frac{2n^3p}R\Bigr)\norm f^2+520n^5b\norm f_\infty^2,\label{eq:sb}
\end{align}
and the same bound as~\eqref{eq:sb} holds for $S_{\cB_v}$.
\end{lemma}

\begin{proof}
The argument follows the triangle sums of~\cite[Lemma~5.5]{CGZ26}. Put $s_w(i)=\ip{D_if}{F_wD_if}\ge0$ and $K=3R\norm f^2+nb\norm f_\infty^2$, so that
$\sum_{i\in \mathrm{st}(w)}s_w(i)\le K$ by (block). We first bound the sums of $\norm{F_CD_if}^2$ by charging.
Assign to each pair $(C,i)$ a vertex $w(i)\in V(C)$ that is an endpoint of $i$; by (order),
$\norm{F_CD_if}^2\le s_{w(i)}(i)$. If, for each vertex $w$ and slot $i\in \mathrm{st}(w)$, at most $m_w$ of
the pairs $(C,i)$ are assigned to $w$, then the sum is at most $\sum_wm_wK$.

For $\cA$, assign $(u,v')$ to $u$, $(u',v)$ to $v$, and $(u',v')$ to its row $u'$. By
\cref{lem:rectangles}(d), $m_u=m_v=n-1$, and $m_{u'}=1$ for the $n-1$ rows $u'\ne u$, so $\sum_wm_w
\le3n$. For $\cB_u$, assign every slot to its row: $m_u=(n-1)(n-2)\le n^2$, and $m_{u'}=n-2\le n$
for the $n-1$ rows $u'\ne u$, so $\sum_wm_w\le2n^2$ by \cref{lem:rectangles}(e). For $\cB_v$,
assign every slot to its column instead.

Next we apply (move) to each pair. There are $3(n-1)^2\le3n^2$ pairs for $\cA$ and at most
$4|\cB_u|\le2n^3$ for $\cB_u$. So
\[
  S_\cA\le4\cdot3nK+3n^2\Bigl(\frac pR\norm f^2+\frac\tau{R^2}\norm f_\infty^2\Bigr)
  =\Bigl(36nR+\frac{3n^2p}R\Bigr)\norm f^2+\Bigl(12n^2b+\frac{3072n^4p^2b}{R^2}\Bigr)\norm f_\infty^2,
\]
and $p^2/R^2\le1/4$ gives~\eqref{eq:sa}. Similarly $S_{\cB_u}\le4\cdot2n^2K+2n^3(\frac
pR\norm f^2+\frac\tau{R^2}\norm f_\infty^2)$, which is~\eqref{eq:sb} since
$8n^3b+2048n^5p^2b/R^2\le520n^5b$.
\end{proof}

\begin{definition}[The comparison map]\label{def:upsilon}
For a function $f$ on $\supp\mu$ and $(C,y)\in\supp\mu^+$, let
$(\Upsilon f)(C,y)=(T_CF_Cf)(y)$.
\end{definition}

\begin{lemma}\label{lem:upsilon}
$\Upsilon$ is local and $\Upsilon1=1$. For every slot $e$ and function $f$,
\[
  \norm{(Q^+_e\Upsilon-\Upsilon Q_e)f}^2=\frac1M\sum_{C\in\cC}\norm{g_C}^2,\qquad
  g_C=(Q^+_eT_C-T_CQ_e)F_Cf+T_C[Q_e,F_C]f,
\]
where $[Q_e,F_C]=(h_C(e)/R)F_CK_eF_C$. In particular $g_C=0$ if $h_C(e)=0$.
\end{lemma}

\begin{proof}
$T_C$ and $F_C$ are local and preserve constants (\cref{lem:local,lem:averaging}). Since
$\mu^+(C,y)=\mu_C(y)/M$, the squared norm on $\supp\mu^+$ is the average over $C$ of the squared
norms under $\mu_C$, and $Q^+_eT_CF_C-T_CF_CQ_e=(Q^+_eT_C-T_CQ_e)F_C+T_C(Q_eF_C-F_CQ_e)$. The
commutator is given by \cref{lem:ke} with the weights $h_C$. If $h_C(e)=0$, then $e\notin C$, so
the first term vanishes by \cref{lem:local}(d), and so does the commutator.
\end{proof}

\begin{lemma}[One rectangle]\label{lem:one-rect}
Assume $np\ge1$, $1000n^2p^3\le1$ and $R\ge1$, and let $f$ be a function.
\begin{enumerate}[label=(\alph*)]
\item If $C\in\cA$, then $\norm{g_C}^2\le\frac{408}p\sum_{i\in C\setminus\{e\}}\norm{D_iF_Cf}^2
  +\frac{13600}{R^2}\norm f^2$.
\item If $C\in\cB_u\cup\cB_v$, then $\norm{g_C}^2\le\frac{12580p}{R^2}\norm f^2+\frac{2720}{R^2}
  \sum_{i\in C}\norm{D_iF_Cf}^2+\frac{1360\tau}{pR^4}\norm f_\infty^2$.
\end{enumerate}
\end{lemma}

\begin{proof}
We use $r_C\le17$ (\cref{lem:masses}). (a) Bound $\norm{g_C}^2$ by twice the sum of the squared
norms of its two terms. By \cref{lem:local}(d) applied to $F_Cf$, the first is at most
$(204/p)\sum_{i\in C\setminus\{e\}}\norm{D_iF_Cf}^2$. The second is
$(2/R)T_CF_CK_eF_Cf$; by \cref{lem:local}(c), \cref{lem:averaging} and \cref{lem:ke}, its squared
norm is at most $(4/R^2)(425/p)(4p)\norm f^2=(6800/R^2)\norm f^2$.

(b) Now $e\notin C$, so $g_C=T_Cq$ with $q=R^{-1}F_Ch$ and $h=K_eF_Cf$. By the first bound of
\cref{lem:local}(c), $\norm{g_C}^2\le85(\norm q^2+p^{-1}\sum_{i\in C}\norm{D_iq}^2)$, and
$\norm q^2\le\norm h^2/R^2\le4p\norm f^2/R^2$. For $i\in C$ we have $i\ne e$, so
$D_ih=K_eD_iF_Cf+[D_i,K_e]F_Cf$ and, by \cref{lem:ke},
$\norm{D_ih}^2\le8p\norm{D_iF_Cf}^2+8p^2\norm f^2$. Applying (move) to $h$, with $\norm
h^2\le4p\norm f^2$, $\norm h_\infty\le2\norm f_\infty$ and $R\ge1$,
\[
  \norm{D_iF_Ch}^2\le4\norm{D_ih}^2+4p^2\norm f^2+\frac{4\tau}{R^2}\norm f_\infty^2
  \le32p\norm{D_iF_Cf}^2+36p^2\norm f^2+\frac{4\tau}{R^2}\norm f_\infty^2 .
\]
Divide by $R^2$, sum over the four slots of $C$ and multiply by $85/p$; adding $85\norm q^2$
gives the claim, with $85\cdot(4+144)=12580$, $85\cdot32=2720$ and $85\cdot16=1360$.
\end{proof}

\begin{proposition}[The query bound]\label{prop:query}
Assume $np\ge1$, $1000n^2p^3\le1$, $b\ge\mu(\maxdeg(x)>\Delta )$ and $R\ge1$. Then for every slot $e$
and function $f$,
\[
  \norm{(Q^+_e\Upsilon-\Upsilon Q_e)f}^2\le\alpha\norm f^2+\beta\norm f_\infty^2,\qquad
  \alpha=\frac{K_1}M\Bigl(\frac{nR}p+\frac{n^2}R+\frac{n^2}{R^2}+\frac{n^3p}{R^2}\Bigr),\quad
  \beta=\frac{K_2n^6b}M,
\]
with $K_1=K_2=10^{12}$.
\end{proposition}

\begin{proof}
By \cref{lem:upsilon} it suffices to bound $\sum_C\norm{g_C}^2$ over $\cA$, $\cB_u$ and $\cB_v$.
For $\cA$, \cref{lem:one-rect}(a), \eqref{eq:sa}, $|\cA|\le n^2$ and $1/p\le n$ give
\[
  \sum_{C\in\cA}\norm{g_C}^2\le\Bigl(\frac{15000nR}p+\frac{1300n^2}R+\frac{14000n^2}{R^2}\Bigr)
  \norm f^2+320000\,n^6b\norm f_\infty^2 .
\]
For $\cB_u$, \cref{lem:one-rect}(b), \eqref{eq:sb}, $|\cB_u|\le n^3/2$, $R\ge1$ and $p\le1/2$ give
\[
  \sum_{C\in\cB_u}\norm{g_C}^2\le\Bigl(\frac{70000n^2}R+\frac{12000n^3p}{R^2}\Bigr)\norm f^2
  +3\cdot10^6\,n^6b\norm f_\infty^2,
\]
using $2720\cdot24\le70000$, $6290+5440\le12000$, and
$2720\cdot520+680\cdot1024/2\le3\cdot10^6$; the same holds for $\cB_v$. The coefficients in the
sum of the three bounds are at most $1.5\cdot10^5$ and $7\cdot10^6$, below $10^{12}$.
\end{proof}

\section{The planted finding bound and the proof of the lower bound}\label{sec:finding}

This section fixes the parameters, proves that finding the planted rectangle needs
$\Omega(n^{19/18})$ queries, and deduces \cref{thm:lower}. From now on
\[
  p=n^{-2/3}/100,\qquad R=(np)^{2/3},\qquad K_3=2\cdot24!\cdot10^{48},\qquad
  K=320K_1+16K_3K_2 .
\]

\begin{lemma}[The parameters]\label{lem:params}
Let $n\ge10^6$. Then $np\ge1$, $1000n^2p^3\le1$, $1/p\le n$, $R\ge1$, $M\ge n^4/16$ and
$\mu(\maxdeg(x)>\Delta )\le K_3n^{-7}$. With $b=K_3n^{-7}$, the coefficients of \cref{prop:query}
satisfy $\alpha+n^2\beta\le Kn^{-19/9}$.
\end{lemma}

\begin{proof}
We have $np=n^{1/3}/100\ge1$ and $1/p=100n^{2/3}\le n$ because $n^{1/3}\ge100$; also $n^2p^3=
10^{-6}$ and $R\ge1$. Since $\binom n2\ge n^2/4$ for $n\ge2$, $M\ge n^4/16$. By
\cref{lem:degree-tail} and $c_0\ge1$, $\mu(\maxdeg(x)>\Delta )\le2ne^{-np}\le2n\cdot24!/(np)^{24}=
K_3n^{-7}$, using $e^y\ge y^{24}/24!$. For $\alpha$, write $\epsilon=n^{1/9}$ and
$c=(np)^{1/3}$, so that $c=\epsilon/100^{1/3}$, $R=c^2$ and $p=c^3/\epsilon^9$. Then
\[
  \frac{nR}p=\frac{n^3p}{R^2}=100^{1/3}\epsilon^{17},\qquad
  \frac{n^2}R=100^{2/3}\epsilon^{16},\qquad\frac{n^2}{R^2}=100^{4/3}\epsilon^{14}.
\]
Since $\epsilon\ge(10^6)^{1/9}=100^{1/3}$, each of the four terms is at most
$100^{1/3}\epsilon^{17}\le5\epsilon^{17}$, so $\alpha\le(16K_1/\epsilon^{36})\cdot20\epsilon^{17}
=320K_1n^{-19/9}$. Finally $n^2\beta\le16K_2n^4b=16K_2K_3n^{-3}\le16K_2K_3n^{-19/9}$.
\end{proof}

Let the \emph{verifier} on output $o$ do the following: if $o$ is a rectangle, query its four
slots and accept if all are filled; if $o$ is a symbol $\bot$ for no answer, make four
arbitrary queries and reject. It accepts every rectangle present in a positive input, and it
rejects every output on $\supp\mu$, where no rectangle is present.

\begin{theorem}[Planted finding bound]\label{thm:finding}
Let $n\ge10^6$. Every algorithm that makes $t$ queries to $y\in\{0,1\}^{n\times n}$ and outputs a
rectangle or $\bot$, and that outputs a rectangle present in $y$ with average probability $\sigma$
when $(C,y)\sim\mu^+$, satisfies $\sqrt\sigma\le(t+4)\sqrt K\,n^{-19/18}$.
\end{theorem}

\begin{proof}
By \cref{lem:params}, \cref{prop:query} applies with $b=K_3n^{-7}$, and $\Upsilon$ is local and
preserves constants by \cref{lem:upsilon}. Apply \cref{thm:comparison} with $\ell=4$ and the
verifier above, with $\alpha_e=\alpha$ and $\beta_e=\beta$ for each of the $n^2$ slots:
$\max_e\alpha_e+\sum_e\beta_e=\alpha+n^2\beta\le Kn^{-19/9}$.
\end{proof}

\begin{lemma}[Masked finder]\label{lem:masked}
Let $n\ge2$. Suppose an algorithm $\mathcal D$ makes $t$ queries to $x\in\{0,1\}^{n\times n}$ and
decides whether a rectangle is present with error at most $1/3$ on every $x$ with at most one
present rectangle. Then there is an algorithm that makes $672t$ queries and, on every $x$ with
exactly one present rectangle $C$, outputs $C$ with probability at least $49/4096$.
\end{lemma}

\begin{proof}
A \emph{mask} is a map $s$ from the $2n$ vertices to $\{0,1\}$, and $x^s$ keeps the edges of $x$
whose two endpoints $w$ have $s_w=1$. A rectangle is present in $x^s$ exactly when it is present
in $x$ and $s$ is $1$ on its four vertices. Hence $x^s$ has at most as many rectangles as $x$, and
if $C$ is the only rectangle of $x$, the correct answer on $x^s$ is $a(s)=\prod_{w\in V(C)}s_w$.

\emph{Masked queries.} A query to $x^s$, controlled by a register holding $s$, costs two queries
to $x$: query $x_i$ into a fresh ancilla, XOR the conjunction of the ancilla with $s$ at the two
endpoints of $i$ into the answer register, and query $x_i$ again to clear the ancilla.

\emph{Amplification.} Run $168=12\cdot14$ independent copies of $\mathcal D$ on $x^s$ and take
the majority answer. If each copy errs with probability at most $1/3$, the majority of $12k$
copies errs with probability at most
$\sum_{j\ge6k}\binom{12k}j3^{-j}(2/3)^{12k-j}\le2^{12k}(2/9)^{6k}=(2^{18}/3^{12})^k\le2^{-k}$,
so at most $\eta=2^{-14}$ here. Let $U_s$ be the unitary that runs the $168$ copies on $x^s$
($336t$ queries), let $P$ flip the sign of the basis states whose majority answer is $1$, and let
$\psi_0$ be the initial state of the copies. Then $\norm{PU_s\psi_0-(-1)^{a(s)}U_s\psi_0}^2$ is
$4$ times the probability that the majority answer differs from $a(s)$, so with
$V_s=U_s^{-1}PU_s$ ($672t$ queries),
\[
  \norm{V_s\psi_0-(-1)^{a(s)}\psi_0}\le2\sqrt\eta=1/64 .
\]

\emph{Interference.} Prepare $2^{-n}\sum_s\lvert s\rangle\lvert\psi_0\rangle$ and apply $V_s$
controlled by the mask register; every branch makes its queries at the same steps, so this costs
$672t$ queries. Since the branches are orthogonal, the resulting state is within $1/64$ of
$2^{-n}\sum_s(-1)^{a(s)}\lvert s\rangle\lvert\psi_0\rangle$. Apply the Hadamard transform to the mask
register. In the ideal state, the amplitude of $\lvert1_{V(C)}\rangle\lvert\psi_0\rangle$, where
$1_{V(C)}$ is the indicator of $V(C)$, is
\[
  2^{-2n}\sum_s(-1)^{\sum_{w\in V(C)}s_w}(-1)^{a(s)}
  =\E_s\Bigl[(-1)^{\sum_{w\in V(C)}s_w}\bigl(1-2a(s)\bigr)\Bigr]=-2\cdot2^{-4}=-\frac18,
\]
because the parity has mean zero, and $a(s)=1$ forces even parity. So the actual amplitude has
absolute value at least $1/8-1/64=7/64$, and measuring the mask register yields $1_{V(C)}$ with
probability at least $49/4096$. The finder outputs the rectangle whose rows and columns are the
selected vertices when exactly two rows and two columns are selected, and $\bot$ otherwise; on
the outcome $1_{V(C)}$ it outputs $C$.
\end{proof}

\begin{proof}[Proof of \cref{thm:lower}]
Let $n=\lfloor N/2\rfloor$ and $n'=N-n\in\{n,n+1\}$. We first prove the second claim. Suppose an
algorithm makes $t$ queries and decides, with error at most $1/3$, whether a bipartite graph with
parts $[n]$ and $\{n+1,\dots,N\}$ and at most one four-cycle contains a four-cycle. On these
graphs, queries to pairs inside a part are answered without information (\cref{sec:preliminaries}),
so we may assume that the algorithm queries only pairs with one vertex in each part; its inputs
are then the $n\times n'$ matrices of cross edge slots. An $n\times n$ matrix $x$ with at most one rectangle becomes such an input
by adding a zero column when $n'=n+1$; this adds no four-cycle, and by \cref{lem:rectangles}(a)
the four-cycles of the graph are the rectangles of $x$. Queries to the added column are answered
without information (\cref{sec:preliminaries}). So the algorithm satisfies the hypothesis of
\cref{lem:masked}, and the resulting finder outputs the unique rectangle with probability at least
$49/4096$ on every input in the support of $\mu^+$ (\cref{lem:masses}(a)). Since $n\ge
5\cdot10^{44}\ge10^6$, \cref{thm:finding} gives
\[
  \frac7{64}\le(672t+4)\sqrt K\,n^{-19/18}.
\]
Now $K=320\cdot10^{12}+32\cdot24!\cdot10^{60}$ and $24!<6.3\cdot10^{23}$, so $\sqrt K\le5\cdot
10^{42}$. Also $n\ge N/3$ and $3^{19/18}\le4$, so $n^{19/18}\ge N^{19/18}/4$, and
$672t+4\ge7N^{19/18}/(1280\cdot10^{42})\ge5.4\cdot10^{-45}N^{19/18}$. Since $N^{19/18}\ge
(10^{45})^{19/18}>6\cdot10^{45}$, we have $4\le0.672\cdot10^{-45}N^{19/18}$, so $672t\ge
(5.4-0.672)\cdot10^{-45}N^{19/18}\ge672\,N^{19/18}/10^{48}$, that is $t\ge N^{19/18}/10^{48}$.

For the first claim, an algorithm that is correct on every $N$-vertex graph is in particular
correct on the bipartite graphs above. Queries to pairs inside a part are answered without
information, and a four-cycle of the bipartite graph is a four-cycle of the $N$-vertex graph and
conversely. So the bound just proved applies.
\end{proof}

\section{The upper bound}\label{sec:upper}

This section proves \cref{thm:upper} by constructing the extended learning graph of
\cref{sec:overview-upper} and bounding its complexities.

\subsection{Extended learning graphs}\label{sec:elg}

We recall the extended learning graphs of Carette, Laurière, and Magniez~\cite[Definitions~3.1
and~3.2]{CLM17}, for disjoint sets $X_0,X_1\subseteq\{0,1\}^I$ as in \cref{thm:dual}.
An \emph{extended learning graph} consists of the following.
\begin{itemize}
\item A finite acyclic directed graph with a root $r$, and a label $S(z)\subseteq I$ for each
  vertex $z$, with $S(r)=\emptyset$. Each arc $\alpha$, from its tail $t(\alpha)$ to its head,
  \emph{loads} an index $j(\alpha)\notin S(t(\alpha))$, and the label of its head is
  $S(t(\alpha))\cup\{j(\alpha)\}$.
\item Weights $w^0_x(\alpha)\ge0$ for $x\in X_0$ and $w^1_y(\alpha)\ge0$ for $y\in X_1$ on every
  arc $\alpha$, which are \emph{consistent}: $w^0_x(\alpha)=w^1_y(\alpha)$ whenever
  $x_\alpha=y_\alpha$ and $x_{j(\alpha)}\ne y_{j(\alpha)}$, where $z_\alpha\in\{0,1\}^{S(t(\alpha))}$
  is the restriction of an input $z$ to $S(t(\alpha))$, its answers before $\alpha$.
\item For each $y\in X_1$, a flow $p_y\ge0$ on the arcs, with $p_y(\alpha)=0$ whenever
  $w^1_y(\alpha)=0$, and a set of \emph{sinks}: the flow out of the root is $1$, the flow is
  conserved at every other vertex that is not a sink, and the label of every sink separates $y$
  from $X_0$, that is, every $x\in X_0$ differs from $y$ at some index of the label.
\end{itemize}
The \emph{negative complexity} of $x\in X_0$ is $C_0(x)=\sum_\alpha w^0_x(\alpha)$, and the
\emph{positive complexity} of $y\in X_1$ is $C_1(y)=\sum_\alpha p_y(\alpha)^2/w^1_y(\alpha)$, where
terms with $p_y(\alpha)=0$ are $0$.

Carette, Laurière, and Magniez also ask that the weights of an arc depend on the input only
through its values on the label of the head, so that the learning graph describes a query
algorithm; the theorem below does not use this, and our learning graph satisfies it.

\begin{theorem}[{\cite[Theorem~3.3]{CLM17}}]\label{thm:elg}
Let $C_0,C_1>0$. If an extended learning graph has $C_0(x)\le C_0$ for every $x\in X_0$ and
$C_1(y)\le C_1$ for every $y\in X_1$, then vectors as in \cref{thm:dual} exist with these bounds.
So some algorithm with at most $2\cdot8192\,(1+\sqrt{C_0C_1})$ queries decides whether its input,
promised to lie in $X_0\cup X_1$, lies in $X_1$, with error at most $1/16$.
\end{theorem}

\begin{proof}
This is the proof of~\cite{CLM17}, written for the vector form. Index the coordinates by the pairs
$(\alpha,\sigma)$ of an arc $\alpha$ and a string $\sigma\in\{0,1\}^{S(t(\alpha))}$. For $x\in X_0$
and $e\in I$, let $a_{x,e}(\alpha,\sigma)=\sqrt{w^0_x(\alpha)}$ if $j(\alpha)=e$ and
$\sigma=x_\alpha$, and $0$ otherwise. For $y\in X_1$, let
$b_{y,e}(\alpha,\sigma)=p_y(\alpha)/\sqrt{w^1_y(\alpha)}$ under the same conditions with $y$ in
place of $x$ and $w^1_y(\alpha)>0$, and $0$ otherwise. Each arc loads one index, so
$\sum_e\norm{a_{x,e}}^2=C_0(x)$ and $\sum_e\norm{b_{y,e}}^2=C_1(y)$.

Fix $x\in X_0$ and $y\in X_1$, and let $A$ be the set of vertices on whose labels $x$ and $y$
agree. A product $a_{x,e}(\alpha,\sigma)\,b_{y,e}(\alpha,\sigma)$ is nonzero only if $j(\alpha)=e$
and $x_\alpha=y_\alpha$, that is, $t(\alpha)\in A$. If moreover $x_e\ne y_e$, the
head of $\alpha$ is not in $A$, and by consistency the product is
$\sqrt{w^0_x(\alpha)}\,p_y(\alpha)/\sqrt{w^1_y(\alpha)}=p_y(\alpha)$ (both sides vanish if
$w^1_y(\alpha)=0$). So $\sum_{e:\,x_e\ne y_e}\ip{a_{x,e}}{b_{y,e}}$ is the flow of $p_y$ on the
arcs that leave $A$. Now sum, over the vertices of $A$, the flow out of the vertex minus the flow
into it. The root lies in $A$ and contributes $1$, since no arc enters it (the label of a head is
not empty). No sink lies in $A$, so every other vertex of $A$ contributes $0$. On the other hand,
arcs with both ends in $A$ cancel, and no arc enters $A$ from outside, since the label of a tail
is contained in the label of the head. So the flow on the arcs that leave $A$ is $1$, which is
the constraint of \cref{thm:dual}, and \cref{thm:dual} gives the algorithm.
\end{proof}

\subsection{The learning graph of the strategy}

Fix
$N\ge1$ and an order on $[N]$. For a graph $G$ and a vertex $v$, the \emph{row} of $v$ is the map
$w\mapsto[vw\in E(G)]$ on $[N]\setminus\{v\}$, and $S_v(G)=N_G(v)$. For $u\ne v$ and
$S\subseteq[N]\setminus\{v\}$, the \emph{continuation row} of $(v,S,u)$ in $G$ is the map
$c(w)=[uw\in E(G)]$ for $w\in S\setminus\{u\}$ and $c(w)=0$ otherwise.

\paragraph{The learning graph.}
The inputs are the adjacency strings of the graphs on $[N]$, indexed by the pairs of distinct
vertices. An \emph{initial segment} of a set $T\subseteq[N]$ is the set of the elements of $T$ up
to one of them, in the order on $[N]$. The vertices are:
\begin{itemize}
\item the root, labelled $\emptyset$;
\item a \emph{row vertex} $(v,D)$ for each vertex $v$ and initial segment $D$ of
  $[N]\setminus\{v\}$, labelled $\{vw:w\in D\}$;
\item a \emph{continuation vertex} $(v,S,u,D)$ for each $v$, $S\subseteq[N]\setminus\{v\}$,
  $u\ne v$ and initial segment $D$ of $S\setminus\{u\}$, labelled
  $\{vw:w\ne v\}\cup\{uw:w\in D\}$.
\end{itemize}
The arcs are:
\begin{itemize}
\item a \emph{row arc} $(v,w)$ for $w\ne v$, which loads $\{v,w\}$, from the row vertex of the
  positions of $[N]\setminus\{v\}$ before $w$ (the root if there are none) to the row vertex of
  those up to $w$;
\item a \emph{continuation arc} $(v,S,u,w)$ for $w\in S\setminus\{u\}$, which loads $\{u,w\}$, from
  the continuation vertex of the positions of $S\setminus\{u\}$ before $w$ (the row vertex
  $(v,[N]\setminus\{v\})$ if there are none) to the continuation vertex of those up to $w$.
\end{itemize}
Each arc adds the pair it loads to the label of its tail, which does not contain it, since
$u,w\ne v$ for a continuation arc. Labels grow along arcs, so the graph is acyclic. A graph $G$
\emph{visits} every row arc, and it visits the continuation arc $(v,S,u,w)$ if $S=S_v(G)$ and the
continuation row of $(v,S,u)$ in $G$ has at most one one before $w$. Both conditions depend only
on the answers of $G$ on the label of the tail.

\paragraph{Weights and flows.}
Fix $\lambda\ge1$ and put $h(k)=(\lambda+k)(\lambda+k+1)/\lambda$. For an arc $\alpha$ and a
string $\sigma$ on the label of its tail, the weights $w_0(\alpha,\sigma)$ and $w_1(\alpha,\sigma)$
are $h(k)$ and $N$ if $\alpha$ is a row arc $(v,w)$, where $k$ is the number of ones of $\sigma$
(the ones of the row of $v$ before $w$), and $1$ and $\max(1,|S|)$ if $\alpha$ is a continuation
arc $(v,S,u,w)$. Let $\alpha$ be an arc that loads $e$, and write $G_e$ for the answer of a graph
$G$ at $e$ and $G_\alpha$ for its answers before $\alpha$. For a graph $G$ without a four-cycle,
put $w^0_G(\alpha)=w_{G_e}(\alpha,G_\alpha)$ if $G$ visits $\alpha$, and $0$ otherwise; for a graph
$H$ with a four-cycle, put $w^1_H(\alpha)=w_{1-H_e}(\alpha,H_\alpha)$ if $H$ visits $\alpha$, and
$0$ otherwise. For
each graph $H$ with a four-cycle, choose vertices $v\ne u$ with $|S_v(H)\cap S_u(H)|\ge2$
(\cref{lem:common}). The \emph{path} of $H$ consists of the row arcs $(v,w)$ and the continuation
arcs $(v,S_v(H),u,w)$ that $H$ visits, and $p_H$ is $1$ on its arcs and $0$ elsewhere.

\begin{lemma}[The learning graph]\label{lem:elg}
For every $\lambda\ge1$, these vertices, arcs, weights and flows form an extended learning graph
for the graphs without a four-cycle ($X_0$) and the graphs with one ($X_1$), in which the end of
the path of each $H\in X_1$ is its only sink.
\end{lemma}

\begin{proof}
\emph{Consistency.} Let $G$ have no four-cycle and $H$ have one, and let $\alpha$ be an arc that
loads $e$, such that $G_\alpha=H_\alpha$ and $G_e\ne H_e$. Then $G$ and $H$ visit $\alpha$
together, and $G_e=1-H_e$, so
$w^0_G(\alpha)=w_{G_e}(\alpha,G_\alpha)=w_{1-H_e}(\alpha,H_\alpha)=w^1_H(\alpha)$.

\emph{The flow.} Let $(v,u)$ be the pair chosen for $H$, let $S=S_v(H)$, and let $c$ be the
continuation row of $(v,S,u)$ in $H$. The row arcs $(v,w)$, in order, form a path from the root to
$(v,[N]\setminus\{v\})$. The positions $w\in S\setminus\{u\}$ before which $c$ has at most one one
form an initial segment of $S\setminus\{u\}$, so the continuation arcs on the path, in order, form
a path from $(v,[N]\setminus\{v\})$. So $p_H$ is a unit flow from the root, conserved everywhere
except at the end of the path. The graph $H$ visits every arc of its path, so $w^1_H>0$ there.

\emph{The sink.} Every common neighbor of $v$ and $u$ lies in $S\setminus\{u\}$, so $c$ has at
least two ones; let $a$ and $b$ be the first two. The path ends with the arc $(v,S,u,b)$, so the
label of its end contains the pairs $va$, $vb$, $ua$ and $ub$, the edges of a four-cycle of $H$. A
graph that agrees with $H$ on these pairs has a four-cycle, so every graph without a four-cycle
differs from $H$ on the label.
\end{proof}

\begin{lemma}[Witness sizes]\label{lem:witness}
Let $\lambda\ge1$.
\begin{enumerate}[label=(\alph*)]
\item For every graph $H$ with a four-cycle, $C_1(H)\le5$.
\item For every graph $G$ without a four-cycle, $C_0(G)\le\sum_v\bigl(Nh(d_v)+3Nd_v\bigr)$.
\item $h(k)\le4(\lambda+k^2/\lambda)$.
\item If $D\ge1$, $\lambda=D$ and $\sum_vd_v^2\le ND^2$, then $C_0(G)\le11N^2D$ for every $G$ as
  in (b).
\end{enumerate}
\end{lemma}

\begin{proof}
By definition, $C_0(G)$ is the sum of $w_{G_e}(\alpha,G_\alpha)$ over the arcs $\alpha$ that $G$
visits, where $e$ is the pair $\alpha$ loads, and $C_1(H)$ is the sum of
$1/w_{1-H_e}(\alpha,H_\alpha)$ over the
arcs of its path. (a) In the row of $v$, each zero costs $1/N$, and there
are at most $N$ of them. The one found after $k$ earlier ones costs
$1/h(k)=\lambda(1/(\lambda+k)-1/(\lambda+k+1))$, so the ones cost at most $\lambda\cdot(1/\lambda)=1$ in all. In the
continuation, each of the at most $|S|$ zeros costs $1/\max(1,|S|)$, and at most two ones are
read, each costing $1$. The total is at most $1+1+1+2=5$. (b) In the row of $v$, a zero after $k$
ones costs $h(k)\le h(d_v)$ and a one costs $N$, so the row costs at most $Nh(d_v)+Nd_v$. For
each $u\ne v$, the continuation row of $G$ has at most one one by \cref{lem:common}, so $G$ visits
all of its at most $d_v$ positions: each zero costs $1$ and the possible one costs $\max(1,d_v)$,
which is $d_v$ when the continuation is nonempty. So each of the at most $N$ continuations costs at
most $2d_v$. (c) Since $\lambda\ge1$, $\lambda+k+1\le2(\lambda+k)$, so $h(k)\le2(\lambda+k)^2/\lambda\le4(\lambda^2+k^2)/\lambda$. (d) By
(b) and (c), the sum is at most $4N^2\lambda+(4N/\lambda)\sum_vd_v^2+3N\sum_vd_v$, and $\sum_vd_v\le
(N\sum_vd_v^2)^{1/2}\le ND$. With $\lambda=D$ this is at most $4N^2D+4N^2D+3N^2D$.
\end{proof}

\begin{lemma}[Degree moment]\label{lem:moment}
Every graph on $N$ vertices without a four-cycle satisfies $\sum_vd_v^2\le2N(N-1)$.
\end{lemma}

\begin{proof}
$\sum_vd_v^2$ counts the triples $(v,a,b)$ with $a,b\in N_G(v)$, so it equals
$\sum_{(a,b)}|N_G(a)\cap N_G(b)|$ over ordered pairs. The $N$ pairs with $a=b$ contribute
$\sum_ad_a\le N(N-1)$, and each of the $N(N-1)$ pairs with $a\ne b$ contributes at most $1$ by
\cref{lem:common}.
\end{proof}

\begin{proof}[Proof of \cref{thm:upper}]
Let $\cG$ and $D$ be as in the theorem. If $\cG$ has no graph with a four-cycle, or none without,
the constant answer needs no query. Otherwise let $X_0$ and $X_1$ be the adjacency strings of the
graphs in $\cG$ without and with a four-cycle, choose a pair $(v,u)$ for each graph in $X_1$, and
take $\lambda=D$. By \cref{lem:elg} this gives an extended learning graph, and by
\cref{lem:witness} we may take $C_0=11N^2D$ and $C_1=5$. So \cref{thm:elg} gives an algorithm with error at most $1/16\le1/3$ and at most
\[
  2\cdot8192\bigl(1+\sqrt{55}\,N\sqrt D\bigr)\ \le\ 2\cdot8192\,(1+\sqrt{55})\,N\sqrt D
  \ <\ 1.379\cdot10^5\,N\sqrt D
\]
queries, where the first step uses $N\sqrt D\ge1$ and the second $\sqrt{55}<7.4162$. For all
graphs, \cref{lem:moment} gives $\sum_vd_v^2\le2N(N-1)\le N(\sqrt{2N})^2$ on the graphs without a
four-cycle, and $D=\sqrt{2N}\ge1$ gives at most $2\cdot8192\,(1+\sqrt{55})\,2^{1/4}N^{5/4}<1.64\cdot
10^5\,N^{5/4}$ queries.
\end{proof}

\begin{remark}[The learning graph is tight]\label{rem:projective}
Let $q$ be the order of a projective plane, and let $G$ be its incidence graph, with
$N=2(q^2+q+1)$ vertices, all of degree $q+1$, and no four-cycle. For each of the $N(N-1)$ ordered
pairs $(v,u)$ with $u\ne v$, $G$ visits at least $q$ continuation arcs, each of weight at least
$1$. So $C_0(G)=\Omega(N^{5/2})$ for every choice of $\lambda$. On the other side, every positive
input reads two ones in its continuation, each costing $1$, so $C_1(H)\ge2$. Hence, whenever this
incidence graph is among the negative inputs, the value $\sqrt{C_0C_1}$ of this learning graph,
with these weights, is $\Omega(N^{5/4})$. This remark is not
used elsewhere and is not formalized.
\end{remark}

\section*{AI use}
\addcontentsline{toc}{section}{AI use}
The results of this paper were obtained by GPT-6.2 Astra with minimal input from me. The Lean formalization of both theorems was developed with Claude
Opus~5.5, with each step audited by GPT-6.2 Astra. A preliminary draft of the paper was written by Claude Opus~5.5 from the
Astra proofs and the Lean development. Claude Opus~5.5 also compared the prose statements and proofs
with the Lean statements and proofs, and searched the literature for missing references.  I then revised the paper to improve the quality of the exposition.

\bibliographystyle{alphaurl}
\bibliography{references}

\clearpage
\appendix
\section{Correspondence with the Lean formalization}\label{app:lean}

The formalization is built on the library \emph{Quantum Query Complexity in
Lean}~\cite{LeeQQC26}, with Lean and Mathlib at version 4.35.0-rc2. The four-cycle proofs are the target \texttt{FourCycle} of~\cite{LeeQQP26}, about
7{,}800 lines.
The library proves the results we cite from~\cite{CGZ26} (\cref{lem:averaging,thm:comparison,lem:block-cgz,lem:move-cgz,lem:ke}),
the domination lemma (from Mathlib's FKG inequality), the extraction of an algorithm from a dual
solution, and the theorem on extended learning graphs (\cref{thm:elg}); none of them is
assumed. Every declaration depends only on the axioms
\lean{propext}, \lean{Classical.choice} and \lean{Quot.sound}. Names in the table are relative to
the namespaces below.

\begin{center}\small
\begin{tabular}{@{}ll@{}}
\toprule
Prefix & Namespace\\
\midrule
(none) & \lean{QuantumQueryProblems.FourCycle}\\
\lean{Lower.}, \lean{Upper.}, \lean{Plain.} & \lean{QuantumQueryProblems.FourCycle.Lower},
  \lean{...Upper}, \lean{...Plain}\\
\lean{Q.} & \lean{QuantumQueryComplexity} (the library)\\
\bottomrule
\end{tabular}
\end{center}

\paragraph{Conventions of the Lean statements.}
\begin{itemize}
\item \emph{Oracles.} The library's native oracle is a value oracle with an idle query index and a
  blank answer sector; its XOR oracle keeps these sectors, and the two simulate each other at two
  queries per query. The proofs run in these models: the lower bounds for XOR algorithms
  (\lean{Lower.detection_lower}) and for native algorithms with half the bound
  (\lean{Lower.detection_lower_std}), the upper bounds with $KN\sqrt D$ native queries,
  $K=8192(1+\sqrt{55})$, and $2KN\sqrt D$ XOR queries.
\item \emph{The standard model.} The library's \lean{Q.Plain.PAlg} and
  \lean{Q.Plain.PlainComputesWithErrorOn} define the model of \cref{sec:preliminaries}: basis $I\times\{0,1\}\times W$ and oracle
  $\lvert e,b,w\rangle\mapsto\lvert e,b\oplus x_e,w\rangle$. A standard algorithm is a library
  XOR algorithm that acts as the identity outside the states with a query index and an answer
  (\lean{Q.Plain.xorComputes_toXor}). Conversely, a library XOR algorithm is simulated with the same
  number of queries (\lean{Q.QAlg.toPlain}, \lean{Q.Plain.plainComputes_toPlain}): the simulation parks its query register
  at a fixed index with the answer in $(\lvert0\rangle+\lvert1\rangle)/\sqrt2$, which an XOR leaves
  unchanged, and a permutation around each query moves an actual query into it. So the two models
  have the same query counts for every nonempty index set (\lean{Q.Plain.plainQueryCounts_eq}).
\item \emph{Graphs.} The library endpoints read an $N$-vertex graph through the unordered pairs of
  \lean{Fin N}, diagonal pairs included (they read $0$). The standard-model endpoints use the pairs
  of distinct vertices (\lean{Plain.OffDiag}, \lean{Plain.offRead}), as in the paper; the passage
  between the two index sets is the library's index restriction with known zeros. A four-cycle is
  four distinct vertices with the four cyclic edges (\lean{IsFourCycle}), chords allowed.
\item \emph{Workspaces.} Every lower bound holds for every finite workspace; every upper bound is
  witnessed by one algorithm on a finite workspace, chosen before the input
  (\lean{Upper.exists_queryCount_upper} and, under a degree promise,
  \lean{Upper.exists_queryCount_family}, in the library's model; \lean{Plain.exists_plain_upper}
  in the standard model). The standard-model statement under a degree promise bounds the least
  query count \lean{Q.Plain.plainQQueryOn}, which is $0$ when no algorithm exists; its proof
  builds the algorithm.
\item \emph{Functions.} The paper's functions $f$ with $\norm f^2=\E\norm{f(x)}^2$ are the library's
  joint vectors (\lean{JVec}) with \lean{jNormSq} and \lean{infNormSq}; local maps are matrices
  between the input registers, and ``preserves constants'' is $\Upsilon\lvert\mu\rangle=
  \lvert\mu^+\rangle$.
\end{itemize}

\begin{longtable}{@{}p{0.2\textwidth}p{0.38\textwidth}p{0.36\textwidth}@{}}
\toprule
Paper & Lean & Differences\\
\midrule
\endhead
\cref{thm:lower} & \lean{Plain.detection_lower_plain}, \lean{Plain.unique_bipartite_detection_lower_plain};
  in the library's models \lean{Lower.detection_lower}, \lean{Lower.unique_bipartite_detection_lower}
  (and \lean{_std}) & Explicit constants as in the paper. The bipartite version reads the
  bits of the cross edge slots $\{0,\dots,n-1\}\times\{0,\dots,n'-1\}$ directly. \\
\cref{thm:upper} & \lean{Plain.detection_upper_plain}, \lean{Plain.detection_upper_rms_plain},
  \lean{Plain.exists_plain_upper}; in the library's models \lean{Upper.detection_upper},
  \lean{Upper.detection_upper_rms} (and \lean{_std}) & Explicit constants $2K\,2^{1/4}N^{5/4}$ and
  $2KN\sqrt D$ in the standard model, which the paper rounds up to $1.7\cdot10^5N^{5/4}$ and
  $1.4\cdot10^5N\sqrt D$, for $N\ge2$ (for $N\le1$ there are no pairs to query and the
  standard model has no states); $K\,2^{1/4}N^{5/4}$ and $KN\sqrt D$ with the native oracle, for
  every $N$. The promise is a predicate on graphs on \lean{Fin N}. \\
\cref{lem:common} & \lean{hasFourCycle_iff_commonNeighbors}, \lean{commonNeighbors_subsingleton} &
  None. \\
\cref{lem:averaging} & \lean{Q.FinDist.lemma_4_2} & Stated for every finite alphabet. \\
\cref{thm:comparison} & \lean{Q.theorem_4_1}, \lean{Q.theorem_4_1_std} & The bound is assumed only
  on the workspace of the algorithm with the verifier appended; the value-oracle form has
  $2q+v$. \\
\cref{lem:domination} & \lean{Q.CondBern.probOf_le_prior} & Proved from Mathlib's FKG
  inequality. \\
\cref{lem:block-cgz,lem:move-cgz} & \lean{Q.CondBern.lemma_4_5}, \lean{Q.CondBern.lemma_4_6} &
  None; as in the paper, no bound $b\le1$ is assumed. \\
\cref{lem:ke} & \lean{Q.CondBern.recordComm_sq_le}, \lean{Q.CondBern.infNormSq_recordComm_mul_le},
  \lean{Q.CondBern.condDiff_comm_recordComm_sq_le}, \lean{Q.FinDist.phaseOp_comm_resolvent} & None.
  \\
\cref{thm:dual} & \lean{Q.exists_algorithm_of_dualPairOn_uniform} & Not formalized in this form,
  and not used by the formal proof, which proves \cref{thm:elg} directly. The library's general
  form of the vector version, \lean{Q.hasDual_of_oriented}, is for total functions. The library's
  promise dual (\lean{Q.DualPairOn}) has one pair of vector families, constrained for every pair
  of inputs; for a dual of cost $c$ the extraction gives error $1/16$ with $8192(1+c)$
  value-oracle queries, and two XOR queries per value-oracle query give $2\cdot8192(1+c)$. \\
\cref{lem:rectangles} & \lean{fourCycles_bipGraph}, \lean{card_rect_fin}, \lean{Rect.edges_injective},
  \lean{card_share_one_fin}, \lean{card_share_two_fin}, \lean{Rect.eq_of_three_le_card_inter},
  \lean{Rect.eq_of_opposite}, \lean{card_mem_edges_fin}, \lean{card_mem_edges_adj_row_fin},
  \lean{card_mem_edges_adj_col_fin}, \lean{card_mem_edges_opp}, \lean{card_oneEndRow_le},
  \lean{card_oneEndCol_le}, \lean{card_oneEndRow_mem_row_fin}, \lean{card_oneEndRow_mem_other_fin},
  \lean{card_oneEndCol_mem_col}, \lean{card_oneEndCol_mem_other}, \lean{mem_edges_of_mem_of_mem}
  & Also proved for parts of any sizes $a\times b$. \\
\cref{def:distributions} & \lean{prior}, \lean{negDist}, \lean{negCB}, \lean{PlantOK},
  \lean{posDist}, \lean{posMix} & $\mu_C$ is defined as $\nu$ conditioned on $C$ being the only
  rectangle; \lean{posDist_mass} recovers the description by $G_C$. \\
\cref{lem:planting} & \lean{one_sub_le_probOf_plantOK} & None. \\
\cref{lem:masses} & \lean{mass_pos_negDist_iff}, \lean{mass_pos_posDist_iff},
  \lean{mass_pos_negDist_setC}, \lean{probOf_plantOK_eq}, \lean{posDist_mass_eq}, \lean{rC_eq},
  \lean{rC_le} & None. \\
\cref{lem:local} & \lean{fiveMap_mulVec_ket}, \lean{jNormSq_fZero_le},
  \lean{jNormSq_fOne_sub_fZero_le}, \lean{jNormSq_fiveMap_mul_le}, \lean{jNormSq_fiveMap_mul_le_div},
  \lean{phaseComm_fiveMap_of_not_mem}, \lean{phaseComm_fiveMap_mul_of_mem},
  \lean{jNormSq_phaseComm_fiveMap_mul_le} & None. \\
\cref{lem:degree-tail} & \lean{negDist_probOf_maxDegIn_gt} & None. \\
\cref{lem:interactions} & \lean{card_interact_le}, \lean{blockInteract_star_le},
  \lean{sum_hC_interact_le} & Part (b) is stated with the input with $\mathrm{st}(w)$ erased
  (\lean{outStar}). \\
\cref{lem:params-basic} & \lean{dThr_le}, \lean{p_mul_dThr_sq_le}, \lean{six_mul_dThr_sq_le},
  \lean{six_mul_p_mul_dThr_sq_le} & None. \\
\cref{lem:star-estimates} & \lean{jNormSq_rectAvg_condDiff_le}, \lean{jInner_starAvg_nonneg},
  \lean{starAvg_block}, \lean{rectAvg_move} & None. \\
\cref{lem:sums} & \lean{rectangle_sums_through_le}, \lean{rectangle_sums_oneEndRow_le},
  \lean{rectangle_sums_oneEndCol_le} & $\cB_v$ is proved directly, not by transposition. \\
\cref{def:upsilon}, \cref{lem:upsilon} & \lean{upsilon}, \lean{upsilon_mulVec_ket},
  \lean{jNormSq_phaseComm_upsilon}, \lean{phaseComm_fiveMap_rectAvg},
  \lean{phaseComm_fiveMap_rectAvg_eq_zero}, \lean{rectAvg_phase_comm} & None. \\
\cref{lem:one-rect} & \lean{g_A_le}, \lean{jNormSq_condDiff_q_le}, \lean{g_B_le} (private, in
  \lean{Lower/QueryBound.lean}) & Same constants. \\
\cref{prop:query} & \lean{queryBound}, \lean{sum_rectThrough_le}, \lean{sum_oneEndRow_le},
  \lean{sum_oneEndCol_le} & Same constants. \\
\cref{lem:params} & \lean{one_le_n_mul_p}, \lean{thousand_mul_le}, \lean{inv_p_le},
  \lean{one_le_ROf}, \lean{card_rect_ge}, \lean{tail_le}, \lean{alpha_add_beta_le} & The density
  is $\max(n,1)^{-2/3}/100$, equal to $p$ for $n\ge1$. \\
\cref{thm:finding} & \lean{finding_bound_params}, \lean{finding_bound_params_std} & The verifier
  is \lean{rectVerifier}; outputs have type \lean{Option}. \\
\cref{lem:masked} & \lean{maskedFinder_successProbOn}, \lean{maskedFinder_prob},
  \lean{hasRect_maskIn}, \lean{walshCoeff_rectMask}, \lean{qNormSq_signedRun_sub_le} &
  Weaker statement, different route. Lean restricts the decider to the masked input with no query
  overhead (queries to masked-out slots become idle queries), converts it to the native oracle at two queries per
  query, and obtains a finder with $672t$ native queries, which is $1344t$ XOR queries; the
  paper's count of $672t$ XOR queries is not formalized. The Lean proof of \cref{thm:lower} uses
  \lean{finding_bound_params_std}, with $7/64\le(1344t+4)\sqrt K\,n^{-19/18}$
  (\lean{Lower.promised_square_bound}) in place of the paper's $672t+4$; both give the constant
  of \cref{thm:lower}. \\
Proof of \cref{thm:lower} & \lean{Lower.promised_square_bound}, \lean{Lower.sqrt_finalConst_le},
  \lean{Lower.promised_of_bip}, \lean{Lower.adjRead_liftBip}, \lean{Lower.hasFourCycle_map_iff},
  \lean{Plain.unique_bipartite_detection_lower_plain_offDiag} &
  Padding and restriction use the library's index restriction with known zeros. The second claim
  for the full adjacency oracle is
  \lean{Plain.unique_bipartite_detection_lower_plain_offDiag}; for algorithms that query only the
  cross pairs it is \lean{Plain.unique_bipartite_detection_lower_plain}. \\
\cref{sec:elg}, \cref{thm:elg} & \lean{Q.ExtLearningGraph}, \lean{Q.ExtLearningGraph.sum_cut},
  \lean{Q.ExtLearningGraph.hasDualOn} & Proved for promise problems directly, not through
  \cref{thm:dual}: the arcs form one of the library's arc systems (\lean{Q.ArcSystem}), whose
  promise dual has cost $\sqrt{C_0C_1}$, and \lean{Q.ExtLearningGraph.sum_cut} is the flow
  identity of the proof. The hypotheses are weaker: the graph need not be acyclic, the flow need
  not be nonnegative, and an arc may load an index already in the label of its tail. The query
  count is the library's extraction, as for \cref{thm:dual}; Lean applies it in the proof of
  \cref{thm:upper} (\lean{Upper.exists_queryCount_family}, \lean{Plain.exists_plain_upper},
  \lean{Plain.detection_upper_rms_plain}) and relaxes the error to $1/3$. \\
\cref{lem:elg} & \lean{Upper.upperGraph}, \lean{Upper.label_head},
  \lean{Upper.node_eq_and_negVisits_iff_of_agree}, \lean{Upper.mem_posPath},
  \lean{Upper.posPath_isChain}, \lean{Upper.posPath_cert} & Lean's row arcs include $w=v$, which
  load the diagonal pair (always $0$); its continuation arcs range over all $S$, $u$ and $w$, with
  a dead end after each arc with $w\notin S\setminus\{u\}$, and no graph visits the extra ones, so
  their weights are $0$. The flow is the indicator of a duplicate-free path from the root
  (\lean{Q.ExtLearningGraph.ofPaths}). A graph reads its weights on an arc at the node where it
  crosses the arc, the arc together with the graph's answers before it (\lean{Upper.Arc.node}). \\
\cref{lem:witness} & \lean{Upper.posCost_le}, \lean{Upper.negCost_le}, \lean{Upper.hW_le},
  \lean{Upper.negCost_le_rms}, \lean{Upper.sum_negArcWeight}, \lean{Upper.sum_posComplexity} &
  Lean's sums include the diagonal row arcs (see \cref{lem:elg}); the bounds are the same. Lean
  states (a) for every graph and every pair of vertices $(v,u)$. \\
\cref{lem:moment} & \lean{Upper.sum_degree_sq_eq}, \lean{Upper.sum_degree_sq_le} & None. \\
Proof of \cref{thm:upper} & \lean{Upper.exists_queryCount_family}, \lean{Upper.exists_queryCount_upper}
  & Graphs on fewer than four vertices use the constant answer
  (\lean{Upper.not_hasFourCycle_of_lt_four}). \\
\cref{rem:projective} & --- & Not formalized. \\
\bottomrule
\end{longtable}

\end{document}